\documentclass{aa} % [longauth] ?

\usepackage[varg]{txfonts}
\usepackage{booktabs}
\usepackage{orcidlink}
\usepackage{subcaption}
\makeatletter
\let\do@mlinenumbers\relax
\let\linenumbers\relax
\let\endlinenumbers\relax
\let\linenumbersep\relax
\let\thelinenumber\relax
\let\makeLineNumber\relax
\makeatother
\newcommand{\trades}{\texttt{TRADES}\xspace}

\newcommand{\mearth}{$M_\oplus$\xspace}
\newcommand{\rearth}{$R_\oplus$\xspace}

\newcommand{\bjdtdb}{BJD$_\mathrm{TDB}$\xspace}

\begin{document}

\title{Transit timing variations and a fourth sub-Neptune in the near-resonant system TOI-125}

\author{
  L.~Naponiello\inst{1}\thanks{Corresponding author \email{luca.naponiello@inaf.it}}
  \and
  P.~Leonardi\inst{2,3}
  \and
  G.~Pichierri\inst{4}
  \and
  M.~Valatsou\inst{5}
  \and
  M.~Damasso\inst{1}
  \and
  C.~Dorn\inst{5}
  \and
  A.~S.~Bonomo\inst{1}
  \and
  A.~Sozzetti\inst{1}
}

\institute{INAF -- Osservatorio Astrofisico di Torino,
           via Osservatorio 20, 10025 Pino Torinese, Italy
           %\email{luca.naponiello@inaf.it}
           \and %2
            Dipartimento di Fisica e Astronomia, Università di Padova, Vicolo dell’Osservatorio 3, 35122 Padova, Italy
           \and %3
           INAF -- Osservatorio Astronomico di Padova, Vicolo dell'Osservatorio 5, 35122 Padova, Italy
           \and %4
           Dipartimento di Fisica, Università degli Studi di Milano, Via Celoria 16, 20133 Milano, Italy
           \and %5
           Institute for Particle Physics and Astrophysics, ETH Zürich, Wolfgang-Pauli-Strasse 27, 8093 Zürich, Switzerland
}

\date{Received 17 August 2026 / Accepted 30 November 2026}

%%--------------------------------------------------------------------------
\abstract
{Systems hosting multiple planets of the same class provide valuable insights into planetary formation and evolution. TOI-125 is a bright ($V=11.0$~mag) K0 dwarf that was identified by TESS as hosting a chain of three sub-Neptunes (TOI-125\,b, c, d). The inner pair lies just short of a 2:1 mean-motion resonance, making the system a prime target to search for transit timing variations (TTVs).}%, while the outer pair is out of resonance (2.18:1).}
{Taking advantage of the extended TESS light curve, we search for TTVs to refine the mass and eccentricity estimates of the known planets together with archival HARPS radial velocity (RV) data, investigate whether they share similar bulk densities, and look for additional planets.}
{We employed an N-body model to perform a dynamical characterization of the system by combining all available transit times with the RVs through a TTV+RV fit, while using a modern Graphics processing unit-accelerated algorithm to search for new transiting events.}% A differential-evolution Monte Carlo sampler followed by an affine-invariant Markov Chain Monte Carlo was employed to explore the posterior distributions.}
{We report the characterization of a fourth transiting planet, TOI-125\,e, which is near a 5:2 mean-motion resonance with planet d (2.46:1) and has an orbital period $P_\mathrm{e}\sim49.059$~d, a radius $R_\mathrm{e} = 3.03\pm0.24$~\rearth, and a mass $M_\mathrm{e} = 5.0^{+2.0}_{-1.0}$~\mearth. Moreover, TOI-125\,b and TOI-125\,c have significant TTV amplitudes of $\sim 1.2$ and $\sim 2.1$~h, respectively, and a common super-period of $\sim 287$~d. The joint analysis further improves the masses of the previously characterized planets: $M_\mathrm{b} = 8.16_{-0.40}^{+0.89}$~\mearth, $M_\mathrm{c} = 7.45_{-0.47}^{+0.77}$~\mearth, and $M_\mathrm{d} = 12.08_{-1.88}^{+0.31}$~\mearth. A fifth signal is present in the RV residuals, peaking at a period ratio of 5:2 relative to planet e. However, we cannot confirm its planetary nature with the present dataset.}
{We find that planet b exhibits an unusually high eccentricity ($e_b\sim0.15$), significantly exceeding both typical values expected from smooth disc-driven migration and that of the similarly massive planet c ($e_c\sim0$). The atmospheric mass fractions increase with orbital distance ($\sim5--10$\%), consistent with photoevaporative sculpting, although formation effects cannot be ruled out.}


\maketitle

%%==========================================================================
\section{Introduction}
\label{sec:intro}

The Transiting Exoplanet Survey Satellite \citep[TESS;][]{Ricker2015} has significantly expanded our understanding of the demographics of nearby exoplanets. By surveying $\sim$97\% of the sky in its primary and extended missions, TESS has delivered thousands of planet candidates around bright, nearby stars that are amenable to intensive ground-based follow-up. % \citep{Guerrero2021}.
Among the most scientifically valuable discoveries are compact multi-planet systems, which enable the investigation of  planetary formation, migration, and atmospheric evolution mechanisms of planets that are influenced by the same host star environment.

TOI-125 (2MASS\,J01342273-6640328, TIC~52368076) is a K0\,V dwarf ($V\sim11.0$~mag, $T_\mathrm{eff} = 5320 \pm 39$~K; \citealt{Nielsen2020}) at a distance of $110.10 \pm 0.14$~pc \citep{Gaia2023} that hosts three transiting sub-Neptune sized planets discovered by TESS in Sectors~1 and~2. \citet{Quinn2019} (hereafter Q19) first identified the system and statistically validated the two inner planets, reporting evidence of up to five signals of varying significance. \citet{Nielsen2020} (hereafter N20) subsequently presented intensive HARPS radial-velocity (RV) follow-up (Sect.\,\ref{sec:harps}), measuring high-precision masses for three planets and detecting a quadratic RV trend.% indicative of an additional outer body.

The TOI-125 system is interesting in several respects. TOI-125\,b ($P_\mathrm{b} \sim 4.654$~d) and TOI-125\,c ($P_\mathrm{c} \sim 9.151$~d) lie just short of the 2:1 mean-motion resonance, with a period ratio $P_\mathrm{c}/P_\mathrm{b} \sim 1.97$. This proximity to resonance is expected to drive transit timing variations (TTVs) with a characteristic super-period $P_{\mathrm{sup}} \sim 287$~d, determined by the resonant offset $\Delta\sim-1.6\%$ \citep{Lithwick2012}. However, Q19 predicted small TTVs of the order of $\sim3$~min using empirical masses, and N20 did not detect any transit timing variation in their analysis, which was limited to the two original TESS sectors. %With an extended photometric baseline and improved time-series photometry from subsequent TESS observations, we demonstrate that TTVs are present and are rather large. However, the masses of the three planets measured through RVs alone by N20 differ significantly from predictions based on their radii and bulk-composition models. 
Although they have nearly the same radius ($R_{\mathrm b,c} \sim 2.7$~\rearth), TOI-125\,b and TOI-125\,c have different masses according to N20, with planet b being more massive and denser ($M_\mathrm{b} \sim 9.5$~\mearth, $\rho_\mathrm{b} \sim 2.6$\,g\,cm$^{-3}$) than c ($M_\mathrm{c} \sim 6.6$~\mearth, $\rho_\mathrm{c} \sim 1.7$\,g\,cm$^{-3}$), suggesting different volatile inventories. Such relatively high densities are also at odds with the observed trend that resonant sub-Neptunes tend to be more inflated, with densities $30$--$40$\% smaller compared to the reference density for planets of the same radii \citep{Leleu2024}. TOI-125\,d is both larger and denser than the inner two planets ($R_\mathrm{d} \sim 2.9$~\rearth, $M_\mathrm{d} \sim 13.6$~\mearth, $\rho_\mathrm{d} \sim 3.0$\,g\,cm$^{-3}$), placing it nominally above the bulk-density locus expected for water-world compositions \citep{Zeng2019}, although the difference is not statistically significant. Planet d also lies wide of the 2:1 mean-motion resonance with TOI-125\,c ($P_\mathrm{d}/P_\mathrm{c} \sim 2.18$). Finally, the non-zero eccentricities inferred by N20 for TOI-125\,b ($e_\mathrm{b} = 0.194^{+0.41}_{-0.36}$) and TOI-125\,d ($e_\mathrm{d} = 0.168^{+0.088}_{-0.062}$) are unusual for a compact multi-planet system, and deserve dynamical scrutiny in light of new data.

This paper is structured as follows. We describe the observations in Sect.~\ref{sec:obs}, then in Sect.~\ref{sec:transit} we report the discovery of a fourth transiting planet, significant TTVs for the b-c pair and the joint photometry+RV analysis. We discuss the results in Sect.~\ref{sec:discussion} and draw conclusions in Sect.~\ref{sec:conclusions}.

%%==========================================================================
\section{Observations}
\label{sec:obs}

\subsection{TESS photometry}
\label{sec:tess}

TOI-125 was observed by TESS in short cadence (2-min integrations) during its primary mission in Sectors~1 and~2 (2018 July 25 -- 2018 September 22), as reported by Q19 and N20. In the extended mission, the star was re-observed in short cadence during Sector~28 (2020 July 30 -- 2020 August 26), Sectors~68--69 (2023 July 29 -- 2023 September 20), and again in Sectors~95--96 (2025 July 25 -- 2025 September 15) yielding a total photometric baseline of $\sim 2500$~days. Although some sectors were also observed at a 20-second cadence, we adopted the 2-min cadence for all sectors to ensure consistency with the initial dataset. The shorter cadence would not significantly improve transit modeling, given the transit
durations ($\gtrsim 2.5$~h), while increasing the
computational cost. All sectors were processed by the Science Processing Operations Center \citep{Jenkins2016} pipeline at NASA Ames Research Center, and we retrieved the Pre-search Data Conditioning Simple Aperture Photometry light curves \citep{Stumpe2012, Stumpe2014, Smith2012} from the Mikulski Archive for Space Telescopes, which have already been corrected for for flux dilution and systematics. The flux dilution correction is negligible in this case, with a TIC contamination ratio $<10^{-3}$.

\subsection{HARPS spectra}
\label{sec:harps}

The High Accuracy Radial velocity Planet Searcher (HARPS; \citealt{Mayor2003}) is a high-resolution, fibre-fed echelle spectrograph installed on the ESO 3.6-m telescope at La Silla Observatory, Chile. We retrieved all publicly available TOI-125 HARPS RVs and activity indicators from the Data Analysis Center for Exoplanets (DACE\footnote{\url{https://dace.unige.ch}}; \citealt{Dace2019}) platform. This dataset is the same one used in N20 and comprises 121 spectra acquired between September 2018 and December 2019, but DACE reduced it automatically using the latest data redution software ({\tt DRS} v3.3.6). The stellar rotation period estimated from the chromospheric activity indicator $\log R'_\mathrm{HK}$, using the classical empirical relation from \citet{Noyes1984}, is $P_\mathrm{rot} \approx 32$~d, consistent with its average low value ($\overline{\log R'_\mathrm{HK}} = -5.00 \pm 0.08$ dex), as already noted by N20. This is also consistent with the significant periodicity at $\sim 35$\,d found in the Generalized Lomb–Scargle (GLS) periodogram \citep{Zechmeister2013} of the full width at half maximum (FWHM) time series, calculated from the cross correlation function (CCF).

\section{Analysis and results}
\label{sec:transit}

\subsection{Search for new planets}
\label{sec:newplanet}

A mono-transit candidate was reported on the Exoplanet Follow-up Observing Program\footnote{\url{https://exofop.ipac.caltech.edu/tess/}} in June 2025. This report was based on a transit-like event observed in Sector~68 at \bjdtdb $\sim 2\,460\,188.727$ (Barycentric Julian Date in Barycentric Dynamical Time), with a depth of $\sim 840$~parts per million or ppm (corresponding to a companion with radius $\sim 3$~\rearth\, assuming the stellar radius derived in N20) and a duration of $\sim 4.5$~h, inconsistent with any previously known planet or candidate in the system. We performed a close inspection of the TESS light curve and found two more events of comparable depth and duration in Sectors~1 (\bjdtdb $\sim 2\,458\,373.495$) and 96 (\bjdtdb $\sim 2\,460\,924.631$). Such transits are compatible with a period of $49.06$~d.

We also acknowledge that an ultra-short period super-Earth candidate ($P\sim0.53$~d, $R\sim1.36$~\rearth) was announced by Q19 and could not be discarded by N20 (unlike a second candidate at $\sim 13.5$\,d that was disproved by N20). Consequently, in order to test the robustness of the transits detected at $49.06$~d and the ultra-short period candidate with the expanded TESS dataset, we opted to search for periodic transit signals using the Cambridge Exoplanet Transit Recovery Algorithm ({\tt CETRA}; \citealt{Smith2025}), a fast and sensitive transit detection algorithm optimized for graphic processing units, which has seen some recent success (see, e.g., the long-period sub-Neptune announced in \citealt{Naponiello2026a}). We recovered a signal precisely at $49.06$~d, with the highest signal-to-noise ratio of 12.6, but none at $0.53$~d; we therefore consider the ultra-short period candidate to be unconfirmed. However, as the TESS mission progresses, the gradual aging of its detectors may contribute to instrumental systematics, potentially complicating the confirmation of this shallow transit-like signal \citep{Binks2024}.% it unlikely that a short-period candidate not confirmed in earlier sectors would be validated in subsequent observations.

\begin{figure}[!ht]
    \centering
        \includegraphics[width=0.5\textwidth]{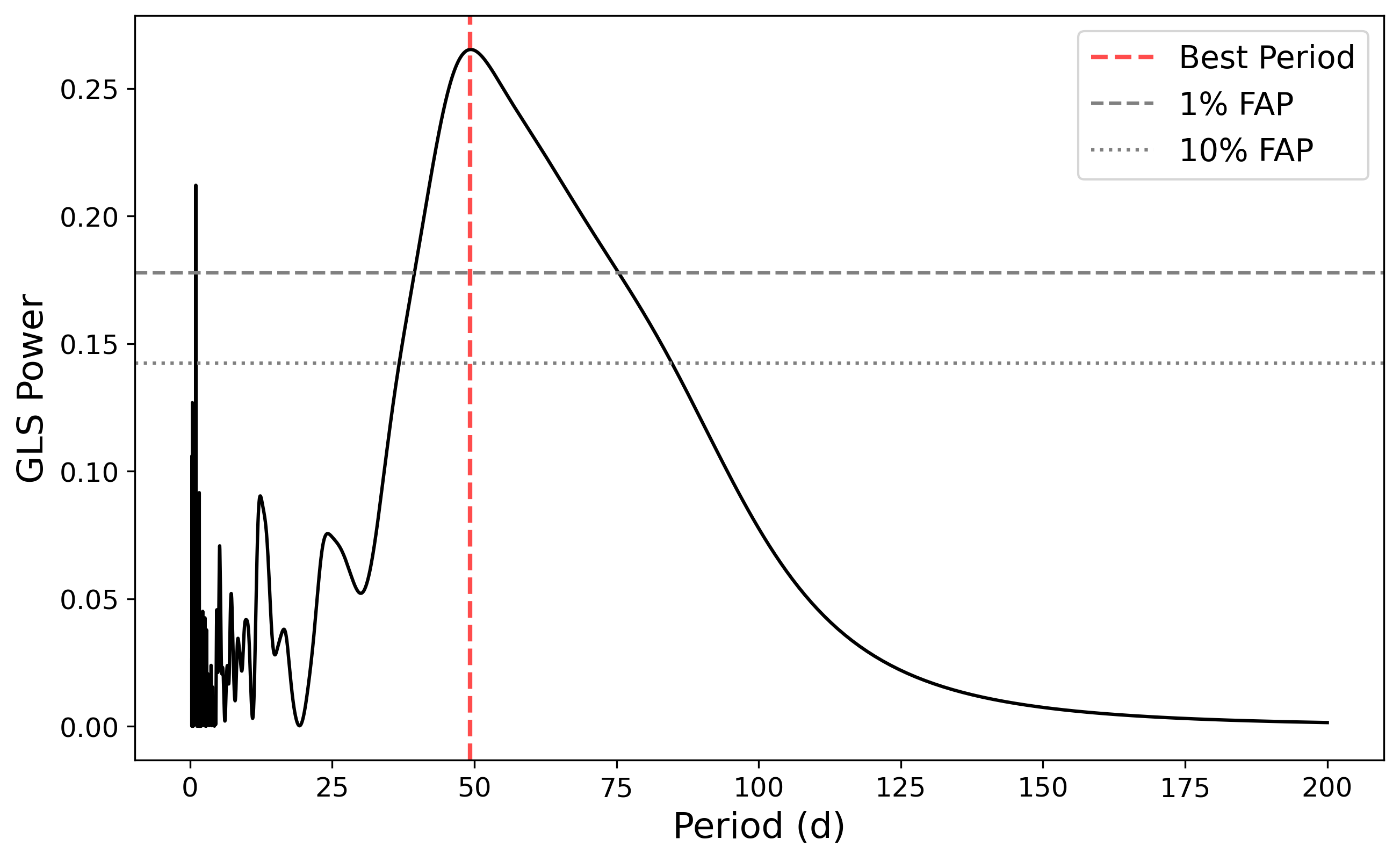}
    \caption{GLS periodogram of the RV residuals after subtracting 3 Keplerians associated with the known planets b, c, and d, along with a long quadratic trend. The main peak is found at $49.3$~d.}
    \label{fig:3p_residuals}
\end{figure}

We then explored the signal content of the HARPS RVs, and noticed that a $49$~d signal is present in the RV residuals, with a false-alarm probability $<0.1$\%, after removing the three known planets, as already clear in Fig.~2 of N20, even without stellar activity modeling. This signal grows only stronger after the further subtraction of a long quadratic trend (Fig.\,\ref{fig:3p_residuals}) which was first noticed in N20, with no other peaks being visible in the residuals (e.g. at the expected stellar rotation period). As further proof that the $49$~d signal belongs to a new transiting planet, we tested the Bayesian evidence of a four-planet + trend model fit against a three-planet + trend one, using the Python wrapper \texttt{juliet} \citep{Espinoza2019}, retrieving $\Delta\ln\mathcal{Z}=6.7$ in favor of the four-planet + trend model. The $49$~d signal was likely suppressed in the N20 final analysis by their Gaussian Process modeling.

\subsection{Individual transit times and TTV signal}
\label{sec:ttv}

Times of inferior conjunction for all individual transits were derived, using \texttt{juliet}, by fitting only short segments of the light curve centered on each transit event. All transits of a given planet were fitted simultaneously with shared transit parameters, while allowing only the individual mid-transit times to vary (more details in \citealt{Naponiello2026}). In total, we derived 36 transit times for TOI-125\,b and 17 for TOI-125\,c (Table~\ref{tab:t0s}). The observed-minus-calculated (O$-$C) diagrams for planets b and c are shown in Fig.~\ref{fig:O_C_trades}. The O$-$C residuals computed with respect to the best-fit linear ephemerides exhibit a clear, anti-correlated, quasi-sinusoidal modulation with semi-amplitudes of $\sim31$ and $59$~min, respectively. The TTVs super-period, measured by fitting a simple sinusoid to the O$-$C of planet~b and c, is $P_\mathrm{TTV} \sim 285$ for both. Analytically, the TTVs super-period for a near-resonant pair is
\begin{equation}
  P_\mathrm{TTV} = \frac{1}{\left|j/P_\mathrm{c} - (j-1)/P_\mathrm{b}\right|},
\end{equation}
where $j = 2$ for the 2:1 resonance \citep{Lithwick2012}. Substituting our best-fit periods, we obtained $P_\mathrm{TTV}^\mathrm{pred} = 274$~d, in good agreement with the observed value.

The formal significance of the TTVs detection is assessed by comparing a constant-period model with a sinusoidal model for each planet using the Bayesian information criterion (BIC): $\Delta\mathrm{BIC} = \mathrm{BIC}_\mathrm{linear} - \mathrm{BIC}_\mathrm{TTV}$. We obtained $\Delta\mathrm{BIC}_\mathrm{b} = 631$ and $\Delta\mathrm{BIC}_\mathrm{c} = 558$, corresponding to overwhelming evidence in favor of TTVs, following the commonly adopted interpretation of BIC differences \citep[e.g.,][]{Kass1995}. 

Finally, the anti-correlation between the TTV signals confirms that the variations arise from genuine mutual gravitational perturbations. We also measure 7 transit times for TOI-125\,d and 3 for TOI-125\,e (Table~\ref{tab:t0s}), which are insufficient for an independent TTV analysis, since they are either too sparse or too few, but are included as constraints in the joint fit (Sect.\,\ref{sec:trades}).% We note that the sixth transit of planet~d was $\sim 20$~min late, so this could be an indication that the third planet also has some variations. All the transits are shown phase-folded in Figure \ref{fig:phased_transits}.

%\begin{figure}
%    \centering
%    \includegraphics[width=1\linewidth]{Figures/125b_OC.png}
%    \includegraphics[width=1\linewidth]{Figures/125c_OC.png}
%    \caption{Observed minus calculated (O$-$C) transit times for TOI-125\,b (upper panel) and TOI-125\,c (bottom panel).}
%    \label{fig:oc}
%\end{figure}
%
%%==========================================================================
\subsection{TTV+RV dynamical modeling}
\label{sec:trades}

%\subsection{The TRADES code}
%\label{sec:trades_code}

We jointly modeled the derived transit times (T$_\mathrm{c}$) and RVs using \trades\ (TRAnsits and Dynamics of Exoplanetary Systems; \citealt{Borsato2014}) a Fortran\,90 code, parallelized with {\tt OpenMP}\footnote{\url{https://www.openmp.org/}}, which directly integrates the N-body equations of motion for a planetary system and generates synthetic observables (RVs and individual transit times) to be fitted with observations. 

%The integrator uses a fourth-order Runge-Kutta scheme with adaptive step-size control.  During the integration, \trades\ identifies transit events by detecting the sign change of the sky-projected star-planet separation function and refines each transit time with bisection. The synthetic RVs are computed as the line-of-sight component of the stellar recoil velocity at the epochs of observed spectra.

We interfaced \trades\ with a two-stage Bayesian exploration. First, we used the differential evolution optimizer \texttt{PyDE} \citep{Storn1997} to locate the region of highest posterior probability, employing a population of 100 individuals evolved for 100\,000 generations. We then initialized an \texttt{emcee} \citep{ForemanMackey2013} Markov chain Monte Carlo analysis from the best-fitting solution, using 100 walkers evolved for $500\,000$ steps and thinning the chains by a factor of 100 to obtain statistically independent posterior samples. The first 200\,000 steps of each chain were discarded as burn-in. We assessed convergence using the Gelman--Rubin statistic \citep{gelmanrubin_1992}, the Geweke diagnostic \citep{geweke_1991}, and the integrated autocorrelation time \citep{goodman_weare_2010}, requiring the total chain length to exceed $50\,\tau_{\rm int}$ for every fitted parameter.

%\subsection{Model setup and priors}
%\label{sec:priors}

We model the system as a 5-body problem (star + 4 planets). 
The free parameters for each planet $k$ include the orbital period $P_k$, the planet-to-star mass ratio $M_k/M_\star$, and the orbital inclination $i_k$. To mitigate boundary biases, we adopted the parametrization $(\sqrt{e_k}\cos\omega_k, \sqrt{e_k}\sin\omega_k)$ in place of directly fitting the eccentricity $e_k$ and argument of periastron $\omega_k$. Furthermore, we parameterized the planetary positions using the mean longitude $\lambda_k = \mathcal{M}_k + \omega_k + \Omega_k$, rather than the mean anomaly $\mathcal{M}_k$ at the reference epoch. The longitude of the ascending node was fixed at $\Omega_k = 180\,\mathrm{deg}$ for planet b while for planets c, d, and e it was allowed to vary within $\Omega_k \in [170,190]\,\mathrm{deg}$. 
This choice was motivated by the expectation that transiting multi-planet system are nearly co-planar, while accounting for the poor constraints on $\Omega_k$ from TTV and RV data alone.
For the RV dataset, we fit a systemic velocity offset ($\mathrm{RV}_\gamma$) and a jitter term ($\sigma_\mathrm{j}$), parameterized in $\log_{2}$ \citep{Borsato2014}. To account for the long-term RV variation reported by N20, we performed two analyses, with and without a quadratic trend. The model including the quadratic trend was strongly preferred, yielding a lower BIC ($\Delta \mathrm{BIC} \approx 28$), and was therefore adopted as our nominal solution. A detailed discussion of the long-term trend is provided in Section~\ref{sec:fifth}.

%The model included seven free parameters per planet: mass m, period P , mean anomaly M , inclination i, longitude of ascending node Ω, and eccentricity vector components e sin ω and e cos ω. Orbital elements are the osculating elements at the reference epoch --- BJD 

The common dynamical reference epoch for the orbital elements was set to $ T_\mathrm{ref, dyn} = 2\,458\,327.0$ ($\mathrm{BJD_{TDB}}$), with an integration time of $T_\mathrm{int} = 2610 $ days. We adopt uniform priors $\mathcal{U}$ for all orbital elements. The eccentricity prior for each planet is $\mathcal{U}(0, 0.5)$, wide enough to encompass the values suggested by the RV-only fit of N20 while preventing nonphysical values.

%We impose a dynamical stability constraint by rejecting all N-body trajectories in which any two planets experience encounters closer than three mutual Hill radii during the integration interval \citep{Deck2013}. This stability prior effectively eliminates the high-eccentricity tail of the posterior.

\subsection{Long-term stability}
\label{sec:results}

\begin{figure*}[!ht]
    \centering
    \begin{tabular}{cc}
        \includegraphics[width=0.45\textwidth]{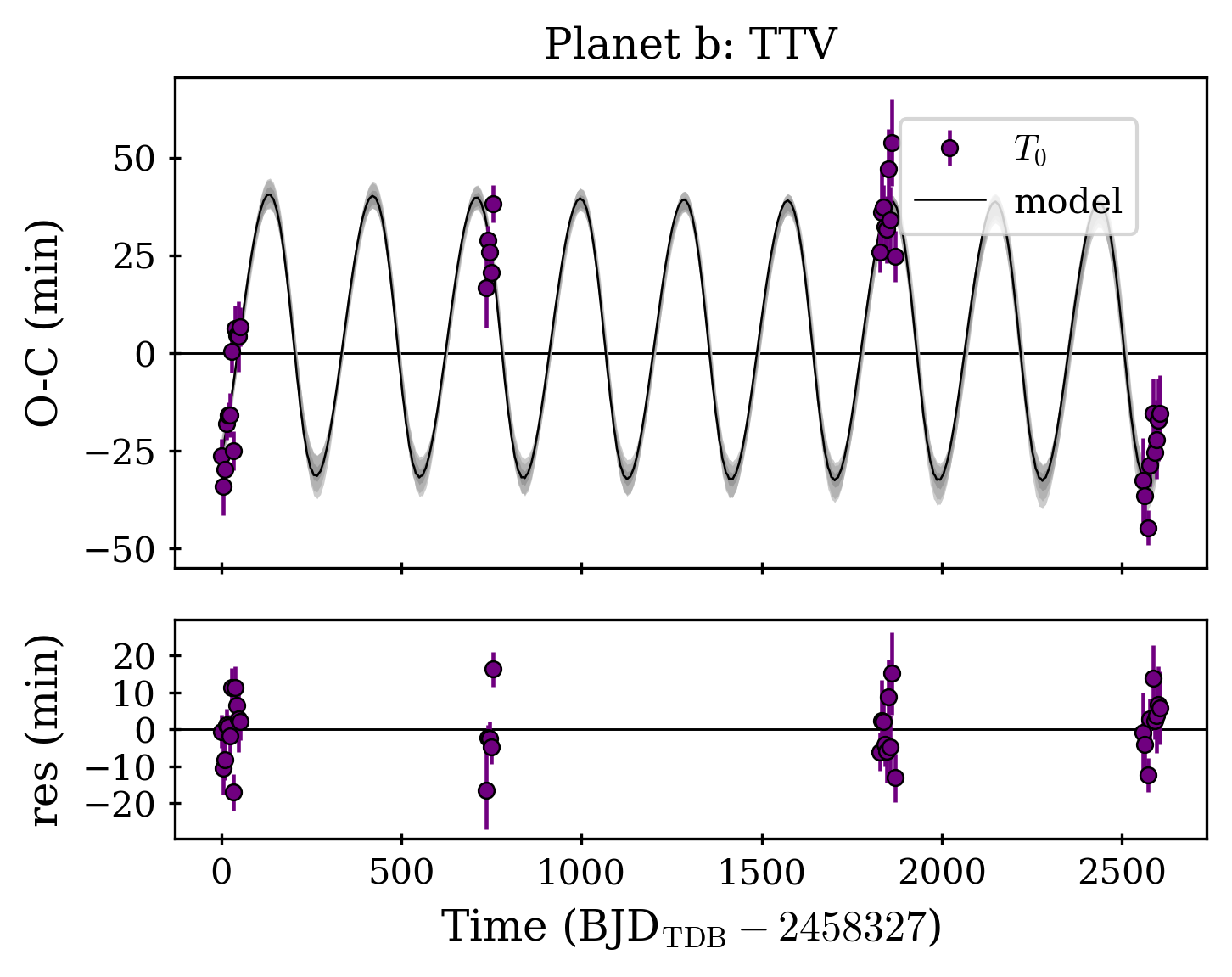} & 
        \includegraphics[width=0.45\textwidth]{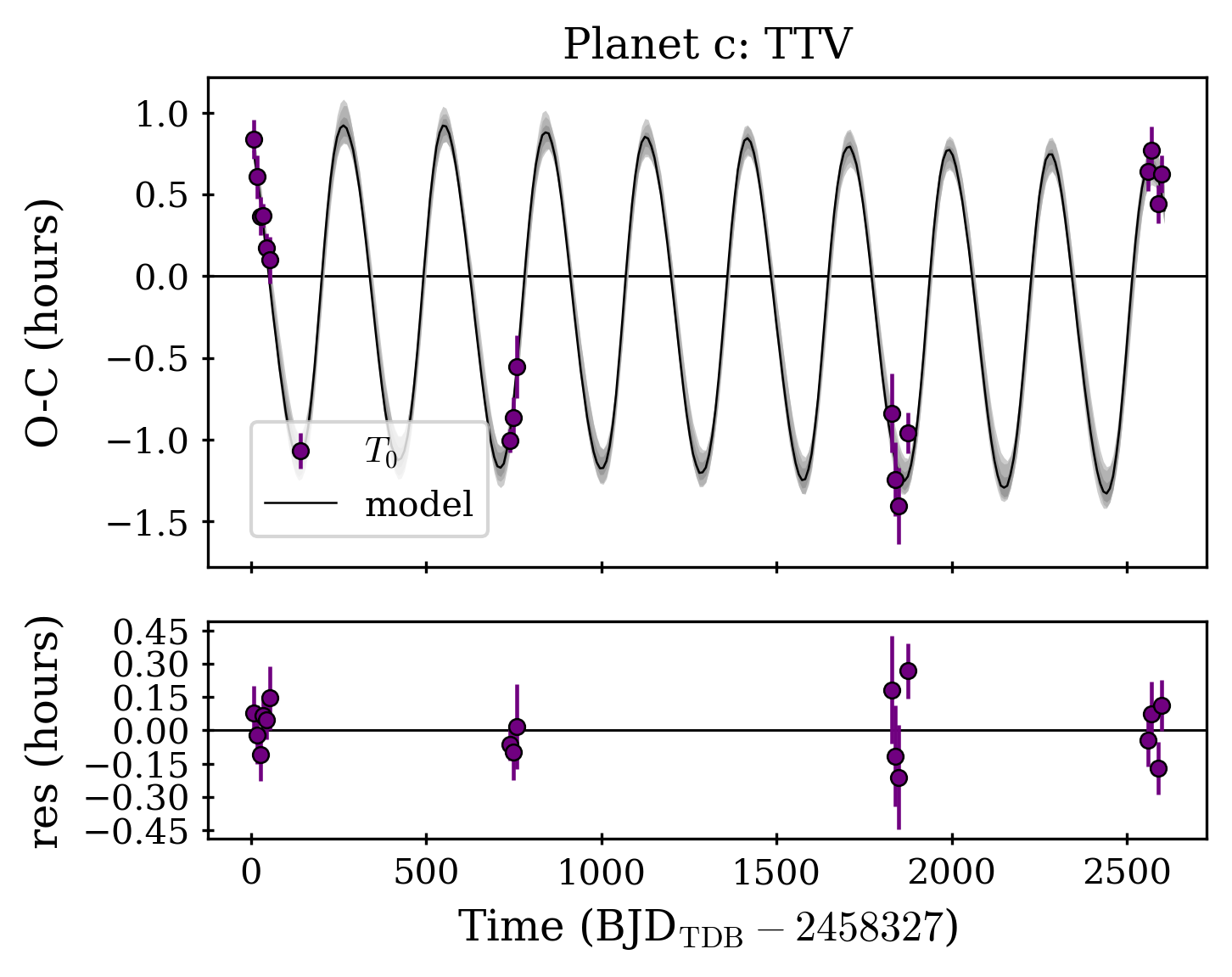} \\
        \noalign{\smallskip} % Small adjustment space between rows
        \includegraphics[width=0.45\textwidth]{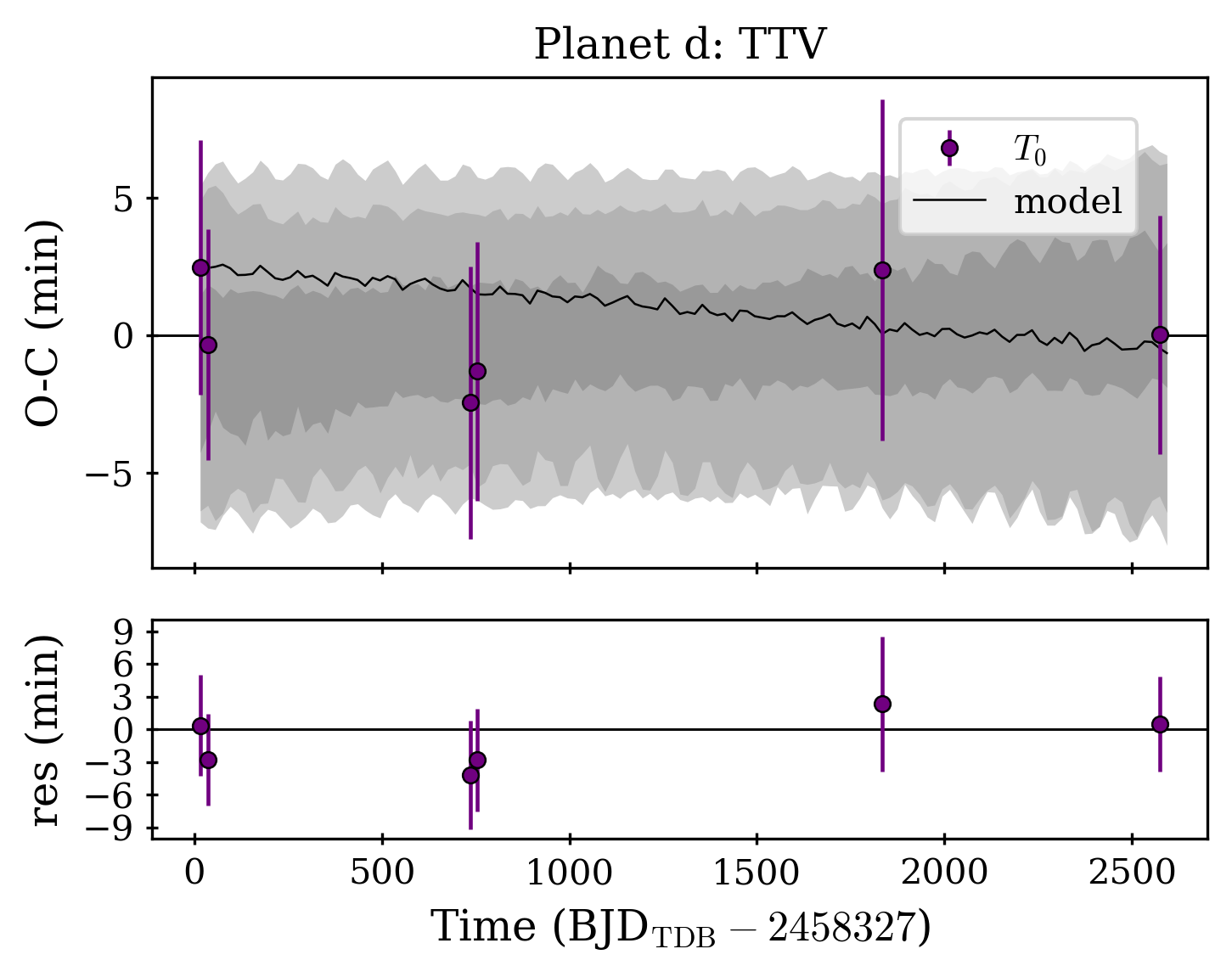} & 
        \includegraphics[width=0.45\textwidth]{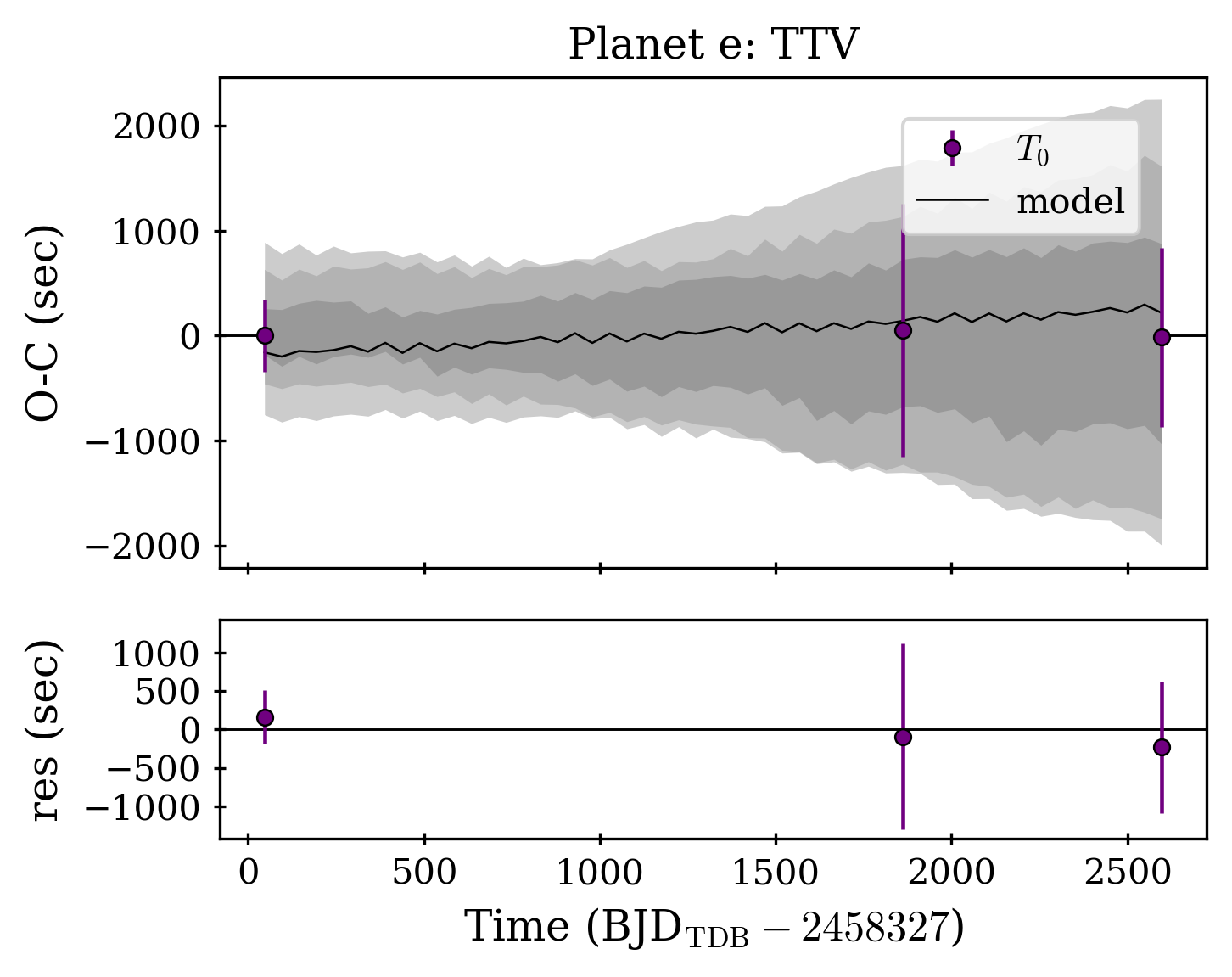} \\
    \end{tabular}
    \caption{Observed-minus-calculated (O-C) diagrams for planets b (top left), c (top right), d (bottom left), and e (bottom right). The best-fit model ($\mathrm{MAP_{HDI}}$) is shown as a black curve in each panel, and the shaded regions represent the 1, 2, and 3$\sigma$ posterior intervals.}
    \label{fig:O_C_trades}
\end{figure*}

\begin{figure}
    \centering
    \includegraphics[width=\columnwidth]{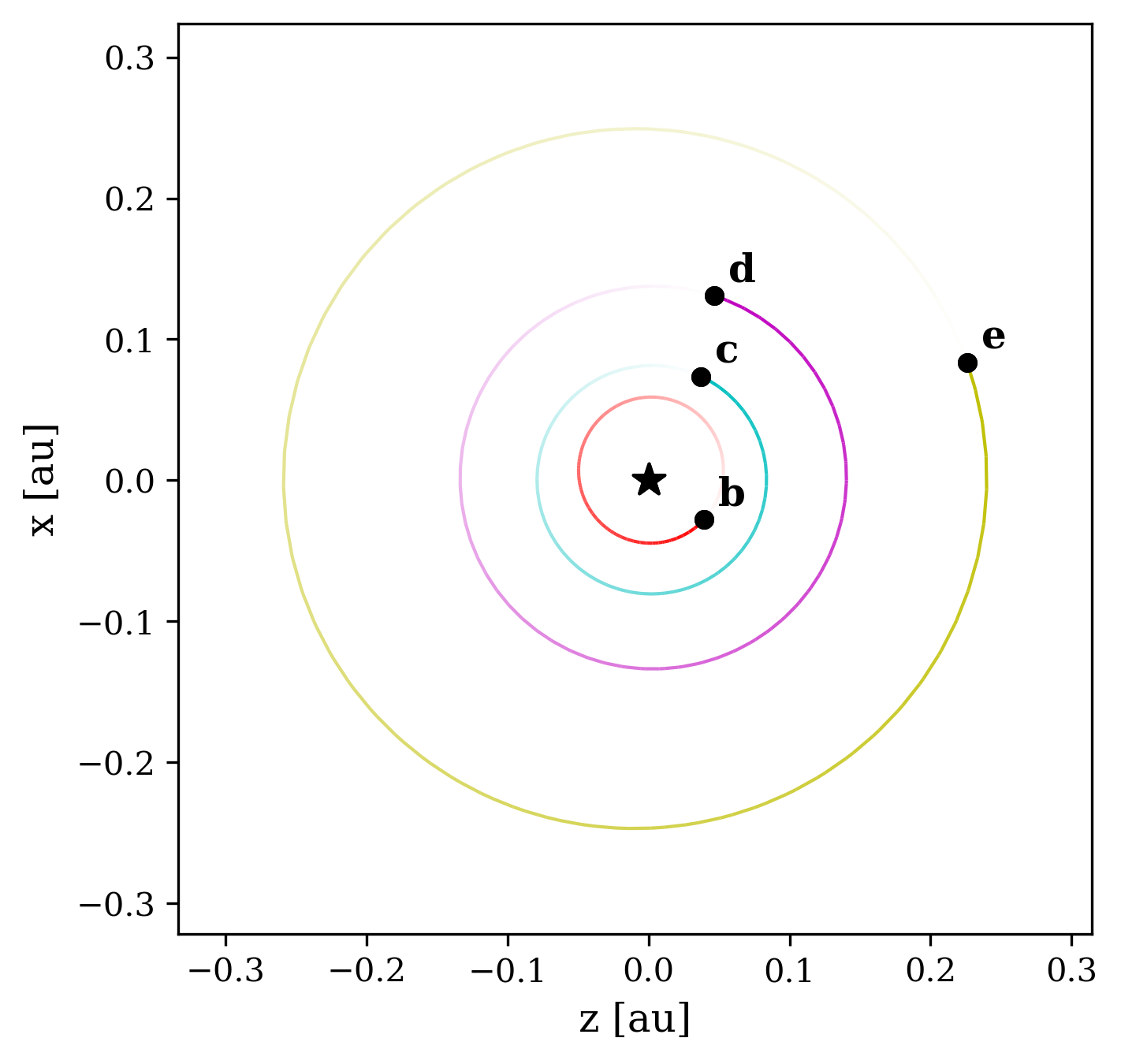}
    \caption{Orbital architecture of the TOI-125 planetary system. The orbits of planets b, c, d, and e are colored red, blue, violet, and green, respectively. The plot was generated using the \texttt{OrbitPlot} class in the \texttt{REBOUND} package.}
    \label{fig:orbits}
\end{figure}

The best-fitting solution, corresponding to the maximum a posteriori (MAP) configuration whose fitted parameters lie within the 68\% highest-density interval (HDI; hereafter $\mathrm{MAP_{HDI}}$), is reported in Table~\ref{tab:planets}. The corresponding orbital architecture, projected onto the $Z$--$X$ plane, is shown in Fig.~\ref{fig:orbits}, while the observed minus calculated ($O\!-\!C$) diagrams for all four planets are presented in Fig.~\ref{fig:O_C_trades}. The posterior distributions of all fitted parameters are shown in Fig.~\ref{fig:corner_plot}.

During the \trades dynamical modeling, the stability of each sampled configuration was monitored by enforcing the AMD-Hill stability criterion (Eq. 26 \citealt{petit_2018}). All posterior samples satisfied this criterion, indicating that they do not results in close encounters or collision with the star according to the analytical AMD-Hill formalism . To further assess the long-term dynamical stability of these solutions beyond this analytical criterion, we performed direct N-body integrations using the \texttt{REBOUND} package \citep{rein_liu_2012, rein_tamayo_2016}.

\begin{figure*}
    \centering
    \includegraphics[width=\textwidth]{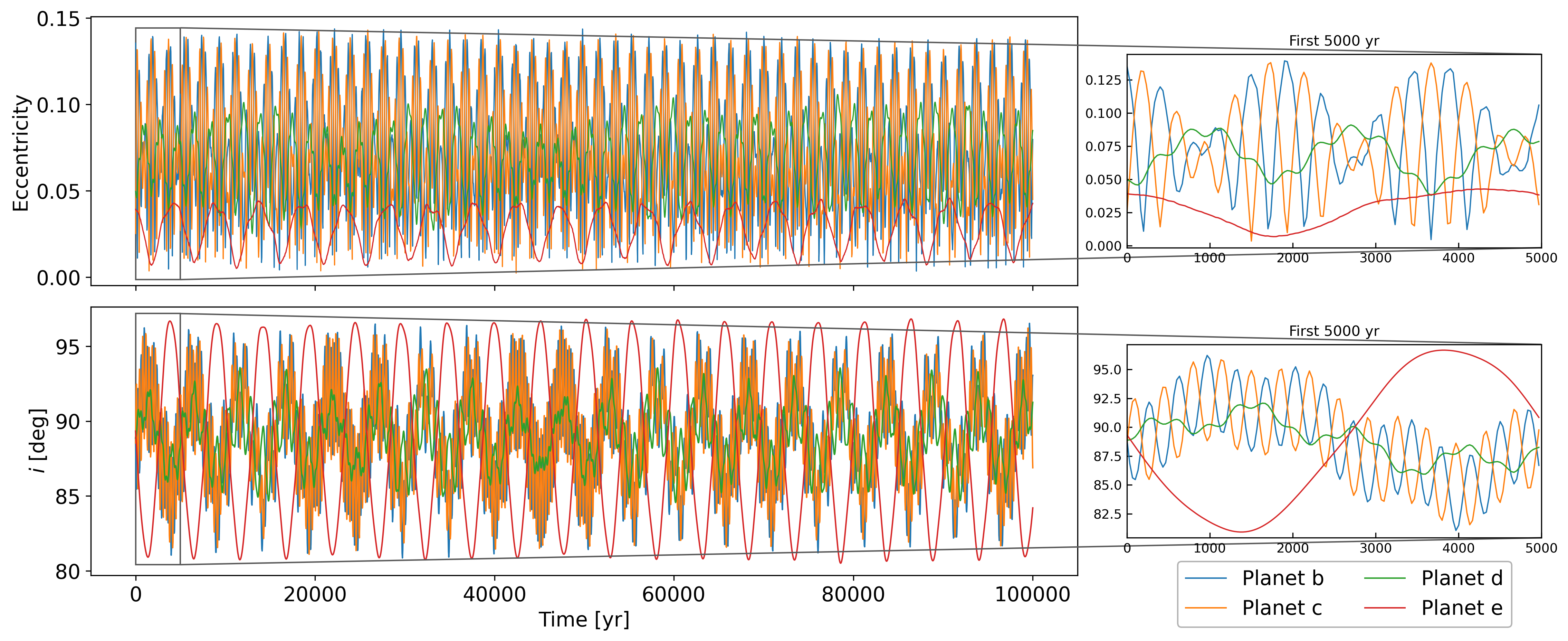}
    \caption{Long-term evolution of the eccentricities (top) and inclinations (bottom) of the four planets over a 100\,000 integration. The insets show a zoom of the first 5\,000, highlighting the secular short-term oscillations.}
    \label{fig:ecc_inc_evolution}
\end{figure*}

We integrated the best-fitting configuration, defined as the maximum a posteriori solution whose parameters lie within the 68\% highest-density intervals, for 100\,000 years using the \texttt{WHFast} symplectic integrator \citep{rein_tamayo_2016}. We adopted a timestep equal to 0.1 times the orbital period of the innermost planet and monitored the evolution of the eccentricities and inclinations of all four planets throughout the integration. Figure~\ref{fig:ecc_inc_evolution} shows substantial, but bounded, oscillations in the eccentricities and inclinations of all four planets throughout the integration period. In particular, planet b and c, exhibit anti-correlated eccentricity variations indicative of a secular exchange of angular momentum between the two planets.
The long-term stability of each configuration was evaluated using the Mean Exponential Growth factor of Nearby Orbits (MEGNO, $\langle Y \rangle$) chaos indicator \citep{cincotta_simo_2000, cincotta_2003}. We considered a configuration to be stable if it remained quasi-periodic ($\langle Y \rangle \lesssim 2$) and no planet underwent large-scale orbital evolution, defined here as reaching a semi-major axis larger than 100 times that of planet~e, indicative of orbital escape or severe dynamical instability. The configuration remain stable for the all duration of the integration. We repeated the same check for 30\,000 random samples from the posterior distribution and found that all of them, expect one, satisfied the criterion.

\begin{table*}[ht]
\centering
\caption{Planetary parameters from the joint \trades\ TTV+RV analysis.}
\label{tab:planets}
\small
\begin{tabular}{lcccc}
\toprule\toprule
Parameter & TOI-125\,b & TOI-125\,c & TOI-125\,d & TOI-125\,e \\
\midrule
\multicolumn{5}{c}{\textit{Orbital parameters}} \\
$P$ (d) & $4.651664_{-0.000021}^{+0.000063}$ & $9.148020_{-0.000029}^{+0.000040}$  & $19.981379_{-0.000066}^{+0.000051}$ & $49.06039_{-0.00015}^{+0.00013}$ \\[4pt]
$T_0$ (\bjdtdb $-2\,457\,000$) & $1355.3564\pm0.00070$ & $1361.9083\pm0.00089$ & $1342.8482^{+0.0027}_{-0.0033}$ & $1373.4915^{+0.0046}_{-0.0048}$ \\[4pt]
$e$ & $0.1475_{-0.0150}^{+0.0073}$ & $0.0154_{-0.0091}^{+0.0162}$ & $0.027_{-0.013}^{+0.028}$ & $0.0142_{-0.0044}^{+0.0303}$\\[4pt]
$\omega$ (deg) & $-13.48_{-0.77}^{+5.53}$ & $-69_{-44}^{+50}$ &  $-42_{-11}^{+47}$ & $80_{-32}^{+40}$ \\[4pt]
$i$ (deg) & $89.49^{+0.35}_{-0.46}$ & $88.38^{+0.36}_{-0.17}$ & $88.87^{+0.38}_{-0.16}$ & $89.33\pm0.03$ \\[4pt]
$a$ (au) & $0.0515^{+0.0012}_{-0.00051}$ & $0.0808^{+0.0019}_{-0.00080}$ & $0.1360^{+0.0032}_{-0.00139}$ & $0.2476\pm0.0058$ \\[4pt]
%$K$ (m\,s$^{-1}$) & $5.38^{+0.30}_{-0.32}$ & $3.14^{+0.28}_{-0.27}$ & $5.89^{+0.37}_{-0.36}$ & $3.61^{+0.41}_{-0.39}$ \\[4pt]
$\mathcal{M}^{(a)}$ (deg) & $53_{-5}^{+2}$ & $225_{-51}^{+45}$& $205_{-53}^{+5}$ & $29_{-38}^{+30}$ \\
\midrule
\multicolumn{5}{c}{\textit{Physical parameters (transit + dynamics)}} \\
$M_p$ (\mearth) &  $8.16_{-0.40}^{+0.89}$  & $7.45_{-0.47}^{+0.77}$ &  $12.08_{-1.88}^{+0.31}$  & $5.0_{-1.0}^{+2.0}$ \\[4pt]
$R$ (\rearth) & $2.709^{+0.057}_{-0.058}$ & $2.757^{+0.075}_{-0.074}$ & $2.880^{+0.099}_{-0.098}$ & $3.03\pm0.24$ \\[4pt]
$\rho$ (g\,cm$^{-3}$) & $2.26^{+0.32}_{-0.30}$ & $1.96^{+0.30}_{-0.27}$ & $2.78^{+0.55}_{-0.49}$ & $0.98^{+0.55}_{-0.45}$ \\[4pt]
$T_\mathrm{eq}^{(b)}$ (K) & $1041 \pm 13$ & $831 \pm 10$ & $640 \pm 8$ & $475 \pm 6$ \\[4pt]
%S_\mathrm{inc}$ ($S_\oplus$) & $303 \pm 19$ & $121 \pm 8$ & $40.4 \pm 2.6$ & $18.0 \pm 1.2$ \\[4pt]
\bottomrule
\end{tabular}
\tablefoot{
$^{(a)}$ $\mathcal{M}$ is the mean anomaly at the reference epoch. $^{(b)}$ Equilibrium temperature assuming zero albedo and full redistribution.%All masses and orbital elements are from the joint \trades\ fit.
}
\end{table*}

\subsection{Comparison of RV and TTV constraints}
\label{sec:comparison}

To assess the complementarity of TTVs and RVs in constraining the architecture of a near-resonant planetary system, we performed two additional analyses: a TTV-only dynamical fit and an RV-only fit using \texttt{juliet} \citep{Espinoza2019}, following the methodology of \citet{Naponiello2022}. %Figure~\ref{fig:posterior_comparison} compares the posterior distributions of the masses and eccentricities of the two inner planets obtained from the RV-only, TTV-only, and joint RV+TTV analyses.

\begin{figure}
    \centering
    \includegraphics[width=\linewidth]{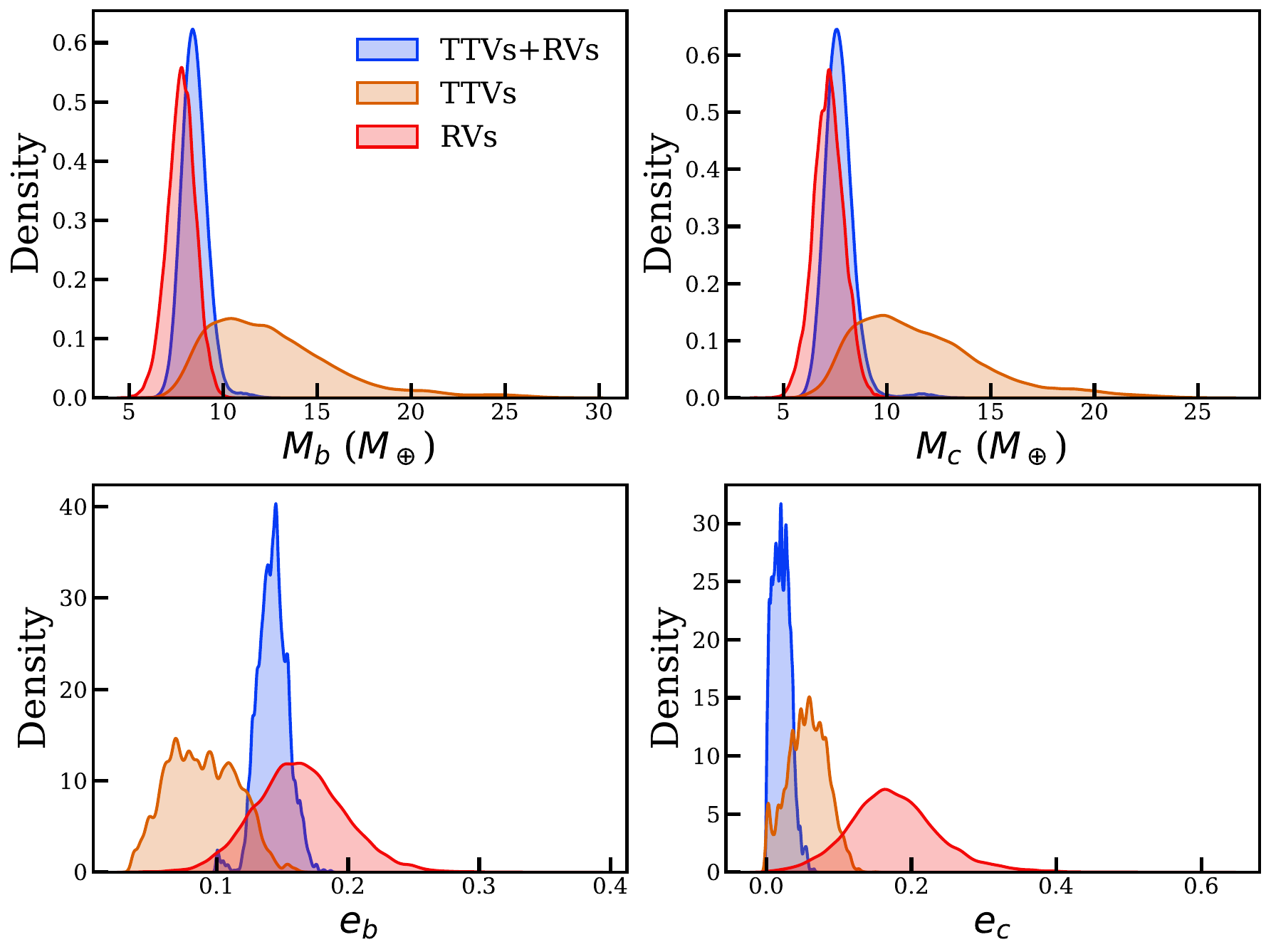}
    \caption{Posterior probability distributions for the masses ($M_\mathrm{b}, M_\mathrm{c}$) and eccentricities ($e_\mathrm{b}, e_\mathrm{c}$) of planets b and c. The plot compares posteriors from TTVs+RVs (blue), TTVs only (orange), and RVs only (red).}
    \label{fig:posterior_comparison}
\end{figure}

The planetary masses inferred from the RV-only and joint RV+TTV analyses are fully consistent within the uncertainties, indicating that the inclusion of TTVs does not introduce any significant changes in the mass determination. This is expected for the outer planets d and e ($M_{\rm d}=11.3\pm1.1\,M_{\oplus}$ and $M_{\rm e}=5.0\pm1.9\,M_{\oplus}$ in the RV-only fit), whose orbital motion is well approximated by a Keplerian model and is therefore largely unaffected by the inclusion of TTVs. For planets b and c, whose mutual gravitational interactions give rise to the observed TTVs, the RV-only analysis still yields compatible mass estimates (i.e. $M_{\rm b}=8.5\pm1.0\,M_{\oplus}$ and $M_{\rm c}=7.73\pm0.92\,M_{\oplus}$) to the RV+TTV one, which are in turn compatible with the values derived in N20. This behavior is illustrated in Fig.~\ref{fig:posterior_comparison}, where the comparison between the RV-only, TTV-only, and joint RV+TTV analyses shows that the planetary masses of the two inner planets remain fully consistent across the different approaches.

In contrast, the combined \trades\ analysis substantially improves the constraints on the orbital eccentricities (Fig.~\ref{fig:posterior_comparison}), highlighting the power of jointly modeling RVs and TTVs to break the degeneracies inherent to each technique individually. While our eccentricity estimate for TOI-125\,b ($e_\mathrm{b} = 0.147^{+0.0073}_{-0.0150}$) is broadly consistent with the value reported by N20 ($e_\mathrm{b} = 0.194^{+0.41}_{-0.36}$), we find a substantially lower eccentricity for TOI-125\,d, $e_\mathrm{d} = 0.027^{+0.028}_{-0.013}$ compared to the N20 estimate of $0.168^{+0.088}_{-0.062}$, suggesting that the eccentricity of planet\,d was previously overestimated. This discrepancy is naturally explained by the inclusion of the TTV information: in an RV-only analysis, the eccentricity and argument of periastron are partially degenerate with the mean anomaly, whereas the TTVs provide an independent constraint on the orbital phase, significantly reducing these degeneracies and leading to a much tighter eccentricity posterior.

%%==========================================================================
\subsection{A candidate fifth signal in the RV residuals or a long-term trend?}
\label{sec:fifth}

\begin{figure*}
    \centering
    \includegraphics[width=\textwidth]{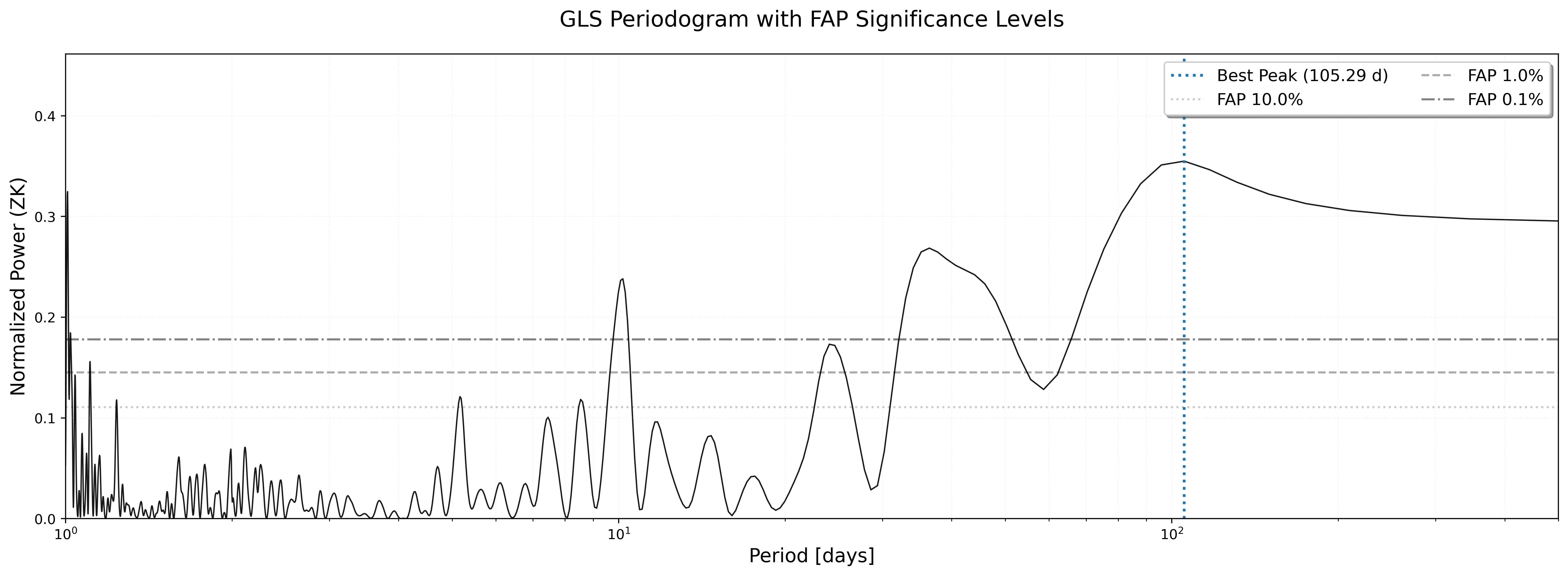}
    \caption{GLS periodogram of the RV residuals after subtraction of the best-fitting \trades\ four-planet model without a quadratic trend. The vertical blue dotted line marks the highest-power peak at a period of 105.29 days, while the horizontal dashed lines indicate the false-alarm probability significance levels of 10\%, 1\%, and 0.1\%.}
    \label{fig:gls_residuals}
\end{figure*}

After subtracting the best-fit four-planet \trades\ model from HARPS RVs, we computed the GLS periodogram of the residuals. A periodic signal is detected at $P_f = 105 \pm 14~d$ with a GLS power corresponding to a false-alarm probability $<0.01$\% (Fig.\,\ref{fig:gls_residuals}), estimated with 10\,000 random permutations. This period is, however, comparable to the observational baseline of the RV data, which spans approximately 106\,d, and may therefore represent only a partial sampling of a longer-period signal. To investigate this possibility, we added a fifth planetary component, adopting a broad period prior of ($P_f \in$ [50, 500]) d, and repeated the dynamical fit with \trades.

The resulting best-fit configuration yielded only weak constraints on the properties of the fifth planet and substantially broadened the posterior distributions of the four previously detected inner planets. We therefore cannot confirm the presence of an additional outer companion with the available data.
%The best-fit semi-amplitude is $K_f = X^{+X}_{-X}$~m\,s$^{-1}$, corresponding to a minimum mass $M_f \sin i = X^{+X}_{-X}$~\mearth\ if of planetary origin. However, the following considerations prevent us from claiming a detection: (i) the FAP of $0.X$\% does not satisfy the conventional $< 0.1$\% threshold for a confident spectroscopic detection, (ii) the Bayesian evidence comparison between the four-planet and five-planet models yields $\ln \mathcal{Z} = X$, indicating only marginal (but not decisive) evidence for the five-planet model.
We conclude that additional RV observations with HARPS are required to confirm or refute this candidate. For the purpose of the dynamical  analysis in this paper, we conservatively adopt the four-planet model along with a quadratic trend.

\section{Discussion}
\label{sec:discussion}
%%==========================================================================
\subsection{Orbital dynamics and system architecture}
\label{sec:resonance}
%\subsection{Near-resonant architecture} % se non abbiamo altre sottosezioni toglierei anche questa
%\label{sec:resonance}

The four planets of TOI-125 exhibit a remarkable period-ratio structure:
\begin{align}
  P_\mathrm{c}/P_\mathrm{b} &\approx 1.968 \quad (\lesssim 2:1), \quad \Delta_\mathrm{b,c}^{2:1} \approx -0.016; \\
  P_\mathrm{d}/P_\mathrm{c} &\approx 2.183 \quad (\gtrsim 2:1), \quad \Delta_\mathrm{c,d}^{2:1} \approx 0.092;\\
  P_\mathrm{e}/P_\mathrm{d} &\approx 2.455 \quad (\lesssim 5:2), \quad \Delta_\mathrm{d,e}^{5:2} \approx -0.018,~\Delta_\mathrm{d,e}^{2:1} \approx 0.2275.
\end{align}
Here, for each pair, $\Delta_\mathrm{out,inn}^{p+q:q}$ is the normalized distances from (exact) $p+q$:$q$ resonance as defined by \citep{Lithwick2012}:

\begin{equation}
    \Delta^{p+q:q} = \left(\left.\frac{P_\mathrm{out}}{P_\mathrm{inn}}\right/\frac{p+q}{q}\right) - 1.
\end{equation}

These relatively large $\Delta$ value would be deemed as not indicative of a ``resonant'' system within the rough classification of \cite{2024AJ....168..239D}, and indeed these planet pairs are most likely out of resonance formally.
{Other systems such as Kepler-11 ($\sim 3.2$~Gyr, G6\,V; \citealt{Bedell2017}), Kepler-20 ($\sim 7.6$~Gyr, G8\,V; \citealt{Buchhave2016}), K2-138 ($\sim 2.9$~Gyr, K1\,V; \citealt{Lopez2019}), and Kepler-444 ($\sim 11.2$~Gyr, K0\,V; \citealt{Campante2015}) demonstrate that near-resonant but formally non-resonant compact architectures can be long-lived and dynamically stable over Gyr timescales. The rather advanced age of TOI-125 ($6.8^{+4.4}_{-4.1}$\,Gyr; N20), well beyond the $\sim 100$-Myr timescale over which first- and second-order commensurabilities appear to be disrupted \citep{2024AJ....168..239D,Hamer2024}, would imply that the observed architecture reflects a post-relaxation equilibrium state.
}

\begin{figure}
    \centering
    \includegraphics[width=1\linewidth]{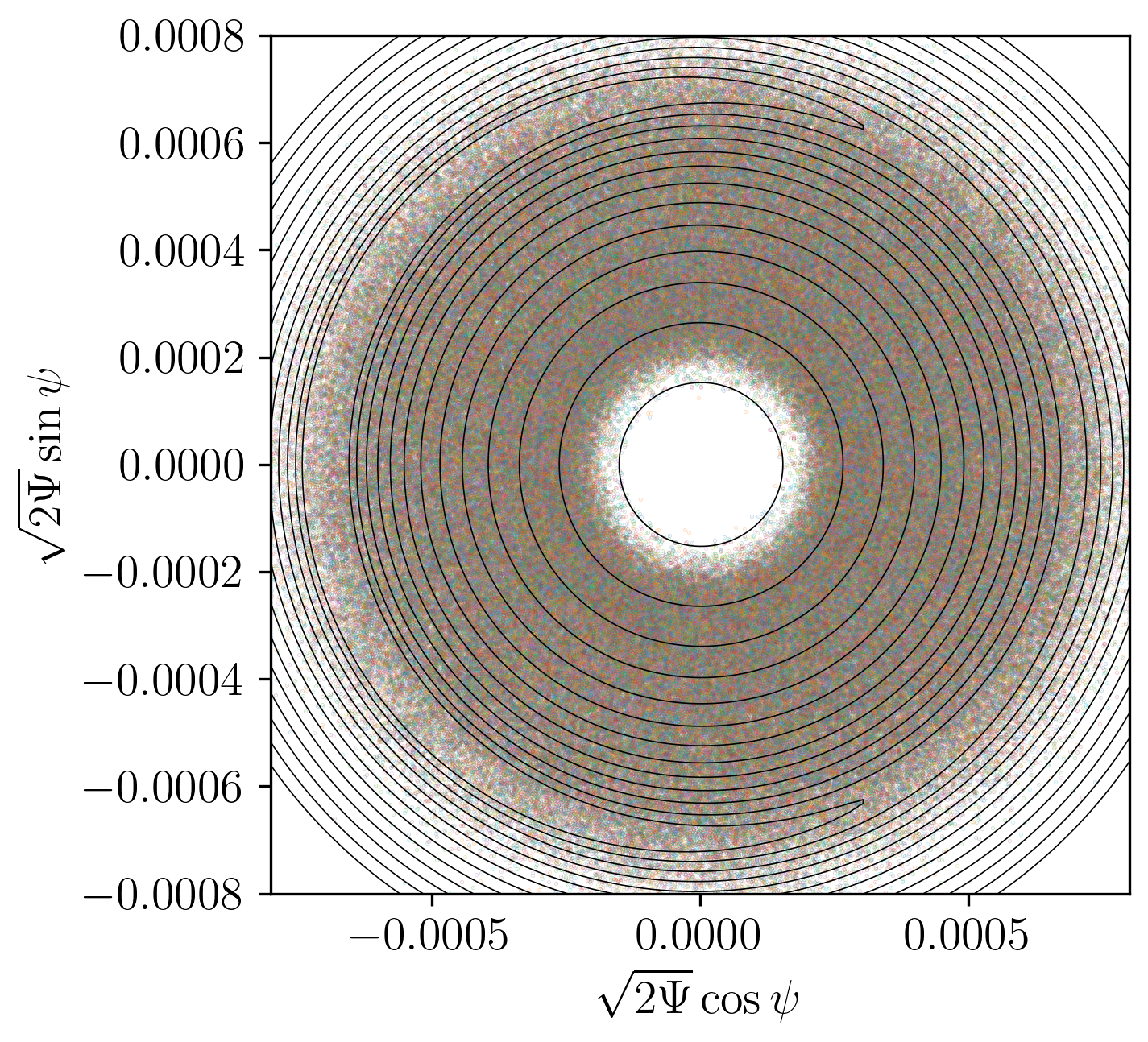}%
    \caption{Resonant phase space for the TOI-125b,c pair, obtained using best-fit planetary and stellar parameters. Overlaid are the outcomes of the evolution from 1024 draws of the posterior distribution.}
    \label{fig:TOI-125bc_state}
\end{figure}

The proximity of the b-c pair to a first-order 2:1 mean-motion resonance is the most dynamically significant, as indicated by the detected TTVs.  Near-commensurable configurations are commonly attributed to disk-driven migration, followed by tidal evolution and/or interactions with leftover planetesimals. These mechanisms alone would however produce period ratios that are slightly larger than the exact 2:1 resonant ratio \citep{2012A&A...546A..71D,Delisle2014,2013A&A...556A..28B,Pichierri2018,2015ApJ...803...33C}. Indeed, this pair is formally outside of resonance, as it occupies the inner circulation region of phase space well outside the resonant domain enclosed by the separatrixes, so that the generalized resonant angle (e.g.\ \citealt{1984CeMec..32..307S,2019AJ....158..238H}) circulates (Fig.\ \ref{fig:TOI-125bc_state}). 
We rule out over-stability \cite{Goldreich2014} as a possible mechanism to explain the period ratio $<$2:1. Over-stability is favored when the outer planet's mass is larger than the inner one's \cite{2015ApJ...810..119D}, which is not the case for planets b and c. We remark that \cite{2026ApJ..1003...87B} recently pointed out that this mechanism may be suppressed near migration barriers such as the inner truncated edge of the disc, where these planets most likely migrated towards. To check this, we ran a suite of capture simulations with planetary masses set to the best fit values and period ratios slightly outside the 2:1 commensurability; migration rates were taken from \cite{2008A&A...482..677C} and the inner edge of the disc was modeled using the prescription of \cite{2024NatAs...8.1408P}. Using various disc profiles (power law exponent for the surface density $=0.5,\,1.5$; flaring index $=1,\,1.5$; disc aspect ratio near the disc inner edge $=0.03,\,0.05,\,0.07$), we found that the 2:1 resonance between planets b and c never becomes over-stable, even after the outer planets d and e (which were also positioned outside of their respective 2:1 resonances for definitiveness) join the chain. 

The non-zero amplitude mode around the stable fixed point of the inner circulation region indicates that the system has retained a finite dynamical action. This could result from incomplete damping during migration and later excitation, which explains the large eccentricity of planet b, given that resonant capture yields eccentricities of order of the aspect ratio of the disc \citep{2005MNRAS.363..153P,Goldreich2014,Pichierri2018}, which we also observe in our capture simulations even after the additional push of the outer planets. For example, \cite{2019MNRAS.482..530T} showed that pairs of planets undergoing convergent migration and capture in resonance can in some simulations go unstable and attain period ratios slightly smaller than exact commensurability and eccentricities of order $10^{-1}$ if the inner planet enters the cavity. We note however that the experiments of \cite{2019MNRAS.482..530T} modeled the cavity as a sharp, discontinuous removal of planet-disc interaction terms, which may be nonphysical. 

\begin{figure}
    \centering
    \includegraphics[width=1\linewidth]{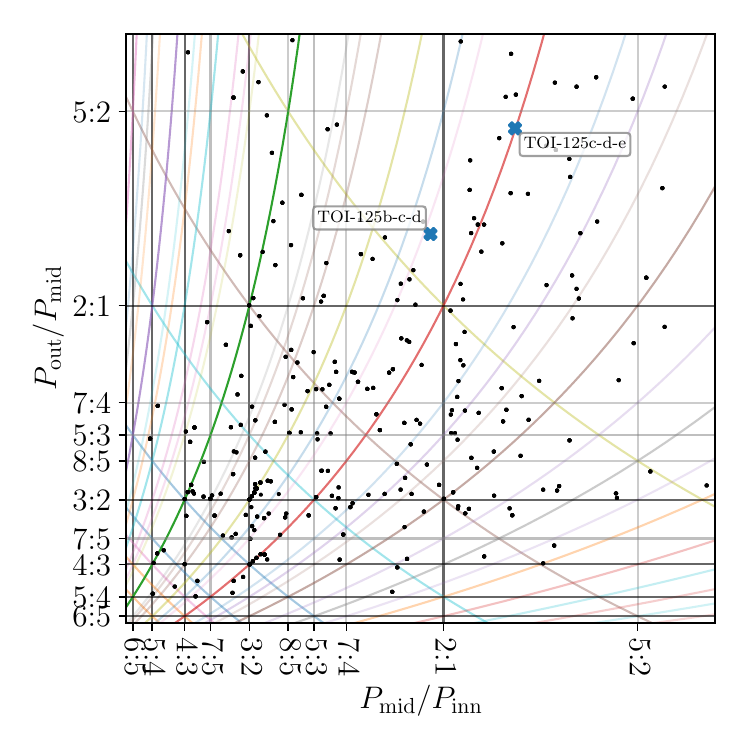}%
    \caption{Resonant network of 2-body resonances (vertical and horizontal lines) and 0th-order 3-body resonances (diagonal curves) for triplets of consecutive planets in the same system. $P_\mathrm{inn}$, $P_\mathrm{mid}$ and $P_\mathrm{out}$ are the orbital periods of the innermost, middle, and outermost planet, respectively. Black dots represent transiting planet triplets from the full exoplanet sample. The labeled blue crosses are the TOI-125 b-c-d and c-d-e triplets.}
    \label{fig:network}
\end{figure}

The c-d-e triplet is far from any strong 2-body resonance (except for planets e' and d's vicinity to the high order 5:2 resonance, reminiscent of the Saturn-Jupiter orbital period ratio), but intriguingly sits extremely close to the $1$:$-3$:$2$ (0th order) 3-body resonance with Laplace angle $\psi_\mathrm{L,cde} = \lambda_\mathrm{c} - 3\lambda_\mathrm{d} + 2 \lambda_\mathrm{e}$, where $\lambda$ are the mean longitudes. This angle can be seen as a combination of the 2:1 2-body resonant angles associated with the c-d pair and d-e pair  containing the longitude of peri-center of planet d (the middle planet in the triplet) for both: $\left(2\lambda_\mathrm{e} - \lambda_\mathrm{d} - \varpi_\mathrm{d}\right) - \left(2\lambda_\mathrm{d} - \lambda_\mathrm{c} - \varpi_\mathrm{d}\right) = \lambda_\mathrm{c} - 3\lambda_\mathrm{d} + 2 \lambda_\mathrm{e}$.
Figure \ref{fig:network} shows the network of 2-body mean motion resonances (horizontal and vertical lines) and of 0th order 3-body resonances (diagonal curves) on a $P_\mathrm{mid}/P_\mathrm{inn}$ vs. $P_\mathrm{out}/P_\mathrm{mid}$ plane. Here, $P_\mathrm{inn}$, $P_\mathrm{mid}$ and $P_\mathrm{out}$ represent, respectively, the orbital periods of the innermost, middle, and outermost planet in any given system's triplet of consecutive planets. % Black dots indicate the distribution of planetary systems with more than 3 planets, and TOI-125 triplets b-c-d and c-d-e are marked in blue and labeled. 
There is an apparent and statistically-significant over-density of systems lying on 3-body resonance lines emerging from the intersection of 2-body resonances \citep{2022MNRAS.513..541C}, with normalized distances from exact resonance ($\Delta$) values typically of order $10^{-2}$. The width of a 0th order 3-body resonance $k_1$:$-(k_1+k_3)$:$k_3$ is a strong function of the resonance index $k_1+k_3$, decreasing exponentially with it \citep{2011MNRAS.418.1043Q,2020A&A...641A.176P}. The TOI-125 triplet b-c-d does not lie inside any such resonance.

These 3-body Laplace-like states that arise as combination of two 2-body resonances are typically seen as indication of a past capture in the latter, followed by dissipative resonant repulsion. 
This explanation cannot work at face value for the TOI-125 c-d-e triplet, given the extreme distance from what would have been a primordial 2:1, and the high eccentricities which would instead have been severely damped at the expense of increasing the period ratios. 
An initial capture in a pure 3-body resonance in the disk phase is unlikely \citep{2016Icar..274...83G}, because these resonances are enclosed by a separatrix (the phase space is to leading order pendulum-like, \citealt{2011MNRAS.418.1043Q,2020A&A...641A.176P}) and never opens at low eccentricities as in the case of 2-body resonances (or the even weaker 1st order 3-body resonances, \citealt{2021CeMDA.133...39P}). 

\begin{figure}
    \centering
    \includegraphics[width=1\linewidth]{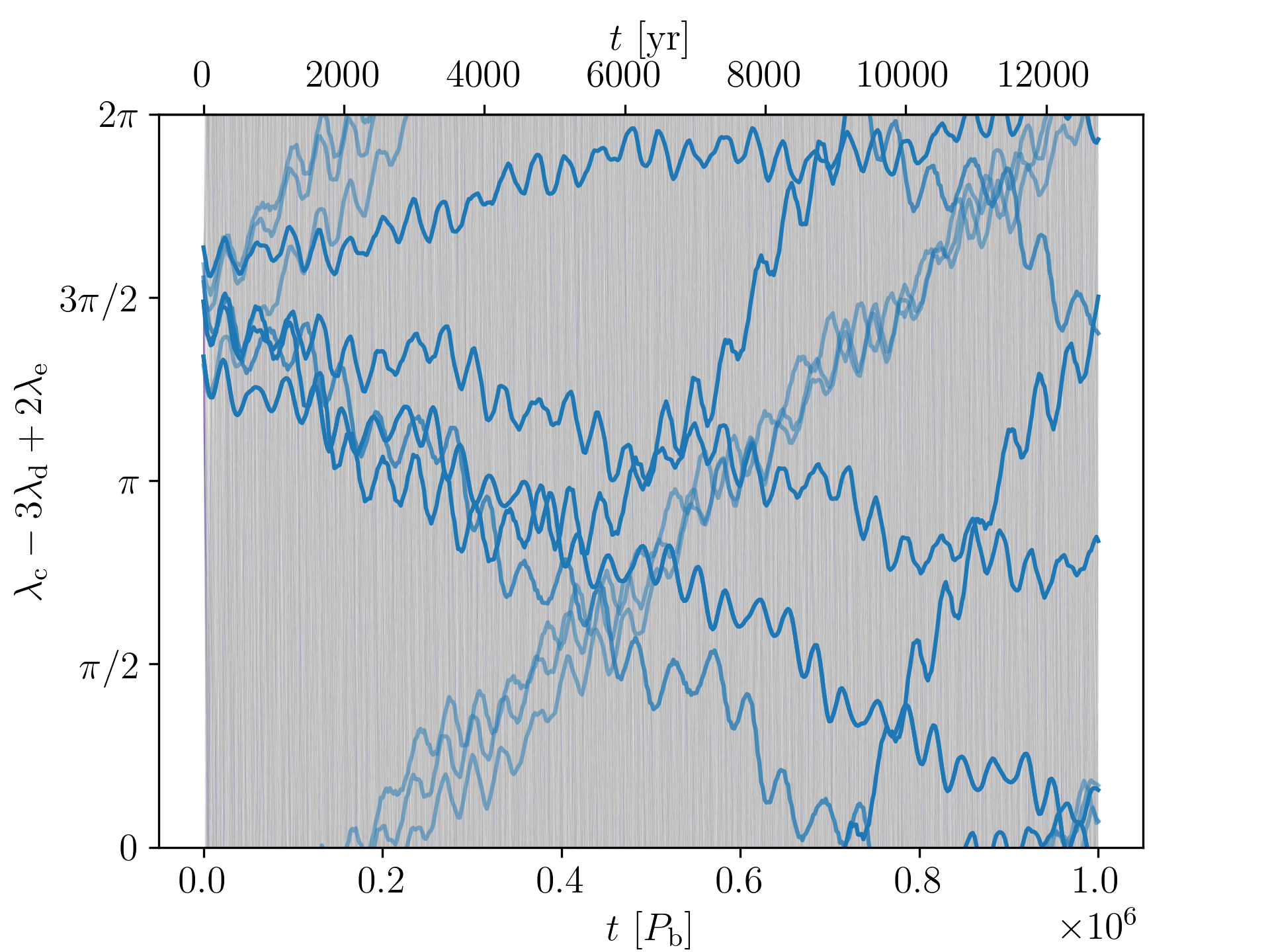}%
    \caption{Evolution of the 0th order $1$:$-3$:$2$ Laplace angle for the c-d-e triplet, taking 1024 draws of the posterior distribution as initial conditions. Most realizations of the system show fast circulation of the angle (semi-transparent lines). Only 10 draws show evidence of libration of this angle for the first $\sim10^{5}$ orbital periods of planet b (thicker opaque blue lines).}
    \label{fig:PsiLcde}
\end{figure}

Figure \ref{fig:PsiLcde} shows the evolution of the Laplace angle $\psi_\mathrm{L,cde}$ from 1024 initial conditions drawn from the posterior distribution over $10^6\,P_1 \approx 12.7\,\mathrm{kyr}$. Only less than about 1\% of these runs show indication of an initial libration of the angle in the first $\sim 10^5\,P_1\sim1\,\mathrm{kyr}$. For the few runs where tentative libration is observed, the libration center appears to be around $1.5\,\pi$, that is, shifted away from $\pi$, which is the value one would expect if the system had started from a 2:1 -- 2:1 resonance and evolved under dissipation \citep{2017A&A...605A..96D}. 

The period ratio $P_\mathrm{c}/P_\mathrm{b} \lesssim 2/1$ with planets b and c formally out of resonance and with non-vanishing action around the fixed point in the circulation region, the vicinity of the c-d-e triplet to the 0th order $1$:$-3$:$2$ Laplace resonance but inconclusive evidence for this resonance to be active, and the large eccentricities all point towards a dynamically richer past. This may possibly have been influenced by an outer perturber on an eccentric orbit (Sect.\ \ref{sec:fifth}), whose determination will help in shedding light on the precise orbital state and dynamical history of the system.

%{\color{red} Possibly add MEGNO indicators}

%Such near-resonant, non-resonant-chain configurations are commonly attributed to disk-driven migration followed by tidal dissipation or stochastic perturbations that overshoot the resonance \citep{Goldreich2014,Pichierri2018}. The slightly super-unity period ratios (e.g.\ $\mathcal{R}_{bc} = 1.968 < 2$) are not atypical and have been observed in numerous Kepler multi-planet systems \citep{Lissauer2011,Fabrycky2014}, however the age of the host star provides a further, independent line of evidence. 

%\subsection{The long-period trend (TBC)}
%\label{sec:outer}
%...
%
%%==========================================================================

\subsection{Mass-radius and interior structure}
\label{sec:mr}

\begin{figure}[h!]
%\centering
\hspace{-0.75 cm}
\vspace{-0.25cm}
\includegraphics[width=8.25cm, angle=90]{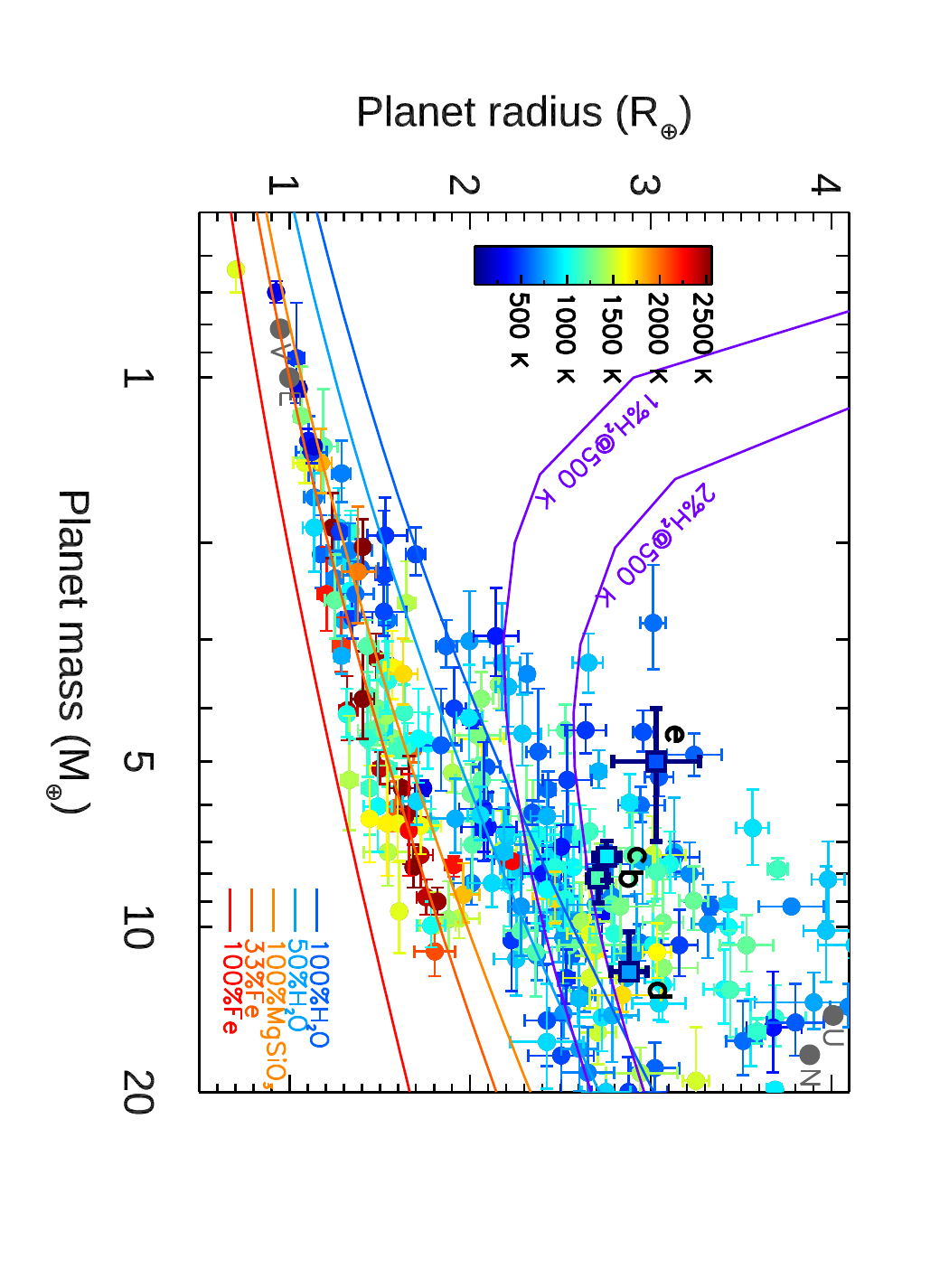}
\vspace{-0.5cm}
\caption{Mass-radius diagram of small ($R \leq 4$\,\rearth) planets with mass and radius determinations better than $4\sigma$ and $10\sigma$, respectively, color-coded by planet equilibrium temperatures. The different solid curves, from bottom to top, correspond to planet compositions of $100\%$ iron, $33\%$ iron core and $67\%$ silicate mantle (Earth-like composition), $100\%$ silicates, $50\%$ rocky interior and $50\%$ water, $100\%$ water, Earth-like rocky interiors with $1\%$ or $2\%$ hydrogen-dominated atmospheres \citep{Zeng2013}. The gray dark circles indicate Venus (V), the Earth (E), Uranus (U), and Neptune (N). The four transiting planets b, c, d, and e are indicated with squares.}
\label{fig:massradius_diagram}
\end{figure}

Figure~\ref{fig:massradius_diagram} shows the position of the TOI-125 planets in the mass-radius diagram of small exoplanets with mass and radius determinations better than $4\sigma$ and $10\sigma$, respectively. All four planets are located above the isocomposition curves of both a hypothetical planet made up of 100\% water and a differentiated Earth-like rocky interior with a 2\% H$_2$-dominated atmosphere \citep{Zeng2013}.
This means that they must have an atmosphere, as also expected from their mean densities $\rho \lesssim 3$\,g\,cm$^{-3}$.

%All four confirmed planets of TOI-125 occupy the sub-Neptune regime ($2.7 \lesssim R \lesssim 3.0$~\rearth), yet their bulk densities span a factor of $\sim$2 (Table~\ref{tab:planets}), 

Even though  the TOI-125 planets have similar radii in the sub-Neptune regime ($2.7 \lesssim R_{p} \lesssim 3.0$~\rearth), their bulk densities span a factor of $\sim$3 (Table~\ref{tab:planets}),
motivating a closer examination of their interior compositions. We analyze the potential composition of the four TOI-125 planets in more detail using the inference model of \citet{DeWringer}, which builds on the interior model of \cite{Dorn2015, Dorn2017} with recent updates from \citet{luo_majority_2024}. 

The underlying forward model comprises three layers: an iron core, a silicate mantle, and a H$_2$-He-H$_2$O atmosphere. For the solid iron core, we adopt the equation of state of hexagonal close-packed iron \citep{hakim_new_2018, miozzi_new_2020}, while for the liquid iron phase we use the equation of state from \citet{luo_majority_2024}. The silicate mantle is composed of silicate species following the equations of state in \citet{sotin2007mass}. The liquid mantle is treated as a mixture of major silicate species \citep{melosh_hydrocode_2007, faik_equation_2018, ichikawa_ab_2020, stewart_shock_2020}. In all cases, the equations of state of the individual components are combined via the additive volume law for ideal mixtures. Both the iron core and silicate mantle are treated as adiabatic. For this application, we assume an Earth-like core-to-mantle mass ratio of 0.325:0.675 (i.e., a mantle mass fraction $f_{\rm mantle}=0.675$ of the core+mantle mass), and additionally fix the mantle iron fraction to 0 and the Mg/Si ratio to the solar value of Mg/Si=0.886, consistent with an Earth-like rocky interior. These simplified assumptions are warranted by the inherently high degeneracy of interior models, where the available observational constraints - primarily mass, radius, and $T_\text{eq}$ - are insufficient to uniquely determine the interior structure.

The H$_2$-He-H$_2$O atmosphere is described following the analytic framework of \citet{guillot_radiative_2010} and \citet{2014_Jin_planetarypopulation}, and consists of an irradiated upper layer above a non-irradiated layer in radiative-convective equilibrium. The planet's intrinsic luminosity is computed following \citet{mordasini_planetary_2020} as a function of planetary mass, atmospheric mass fraction ($M_{\rm atm}\,(M_{\rm p})$), and system age. The water mass fraction is parametrized by the atmospheric metal mass fraction $Z_{\rm env}$, and the hydrogen-to-helium ratio is fixed to solar. The two atmospheric components, H$_2$/He and H$_2$O, are mixed using the additive volume law; we adopt the equation of state of \citet{1995_Saumon_EOS} for H$_2$/He and the ANalytic Equations of State \citep{1990_thompson_aneos} for H$_2$O. We additionally assume a constant atmospheric opacity of $\kappa = 10^{-2}$~cm$^2$ g$^{-1}$. The transit radius is defined as the level where the chord optical depth reaches $\tau_\text{ch} = 0.56$ \citep{2008Lecavelier}.

For the inference, we employ polynomial chaos Kriging surrogate modeling to approximate the global behavior of the forward model, replacing it within the MCMC framework \citep{DeWringer}. The planetary mass, radius, and equilibrium temperature are taken from the joint transit and RV analysis (Table~\ref{tab:planets}), while the stellar age is adopted at $6.8^{+4.4}_{-4.1}$\,Gyr, as mentioned in Section~\ref{sec:resonance}. These quantities are treated as observational data. The adopted prior distributions and fixed model parameters are listed in Table~\ref{tab:interior_results}, and the full posterior distributions are shown in Figure~\ref{fig:surrogate_posteriors} and summarized in Table~\ref{tab:interior_results} (see the Appendix for details). The surrogate model root mean square error (RMSE) values, which describe typical absolute error in the surrogate's predictions, are 0.19, 0.15, 0.31, and 0.17\,M$_\oplus$ for the mass of planets b, c, d, and e respectively, and 0.047, 0.057, 0.080, and 0.13\,R$_\oplus$ for the radius. The observed mass uncertainties range from 0.77–2.0\,M$_\oplus$ and radius uncertainties from 0.058–0.24\,R$_\oplus$, meaning the surrogate errors are below the observational uncertainties in all cases and do not meaningfully contribute to the inferred posteriors.

Consistent with their low bulk densities and sub-Neptune radii, we infer substantial volatile envelopes for all four planets. The inferred atmospheric masses, expressed as $\log(M_{\rm atm}\,(M_{\rm p}))$, are broadly similar across the system as shown in Table~\ref{tab:interior_results}, corresponding to atmospheric mass fractions of roughly 5--10\,\%. The inferred core+mantle masses range from 4.9 $\pm$ 1.5~M$_\oplus$ (TOI-125\,e) to 11.8 $\pm$ 1.3~M$_\oplus$ (TOI-125\,d), consistent with the measured bulk masses. The atmospheric metallicities are only weakly constrained, with $Z_{\rm env}$ values of 0.33 $\pm$ 0.21, 0.31 $\pm$ 0.18, 0.32 $\pm$ 0.19, and 0.26 $\pm$ 0.16 for planets b through e, respectively; nevertheless, the posteriors are broadly consistent with super-solar envelope metallicities in all cases, though we note a known degeneracy between $Z_{\rm env}$ and $M_{\rm atm}\,(M_{\rm p})$.

\begin{table*}
    \centering
    \caption{Prior distributions, posterior marginals, and surrogate model
    validation metrics for the interior structure characterization of
    the TOI-125 planets.}
    \label{tab:interior_results}
    \renewcommand{\arraystretch}{1.25}
    \setlength{\tabcolsep}{3pt}
    \small
    \begin{tabular}{lccccccccc}
    \hline\hline
    & \multicolumn{2}{c}{\textit{Priors}}
    & \multicolumn{3}{c}{\textit{Posterior marginals}}
    & \multicolumn{2}{c}{\textit{Surrogate ($M_{\rm p}$)}}
    & \multicolumn{2}{c}{\textit{Surrogate ($R$)}} \\
    \cline{2-3}\cline{4-6}\cline{7-8}\cline{9-10}
    Planet
    & $M_{\rm p}$ ($M_\oplus$)
    & $T_{\rm eq}$ (K)
    & $\log(M_{\rm atm})$
    & $M_{\rm core+mantle}$
    & $Z_{\rm env}$
    & $R^2$
    & RMSE ($M_\oplus$)
    & $R^2$
    & RMSE ($R_\oplus$) \\
    \hline
    TOI-125\,b
    & $\mathcal{N}(8.16,0.89)$
    & $\mathcal{N}(1041,13)$
    & $-1.32 \pm 0.30$
    & $7.96 \pm 0.66$
    & $0.33 \pm 0.21$
    & $0.9585$ & $0.195$
    & $0.8871$ & $0.0466$ \\
    TOI-125\,c
    & $\mathcal{N}(7.45,0.77)$
    & $\mathcal{N}(831,10)$
    & $-1.23 \pm 0.23$
    & $7.22 \pm 0.55$
    & $0.31 \pm 0.18$
    & $0.9613$ & $0.149$
    & $0.9757$ & $0.0570$ \\
    TOI-125\,d
    & $\mathcal{N}(12.08,1.88)$
    & $\mathcal{N}(640,8)$
    & $-1.16 \pm 0.19$
    & $11.76 \pm 1.31$
    & $0.32 \pm 0.19$
    & $0.9728$ & $0.308$
    & $0.9657$ & $0.0797$ \\
    TOI-125\,e
    & $\mathcal{N}(5.00,2.00)$
    & $\mathcal{N}(475,6)$
    & $-1.01 \pm 0.19$
    & $4.92 \pm 1.49$
    & $0.26 \pm 0.16$
    & $0.9920$ & $0.175$
    & $0.9583$ & $0.1289$ \\
    \hline
    \end{tabular}

    \tablefoot{Priors shared by all planets are $M_{\rm atm}\,(M_{\rm p}) \sim {\rm log\,}\mathcal{U}(0.01,0.15)$, $Z_{\rm env} \sim \mathcal{U}(0.1,0.9)$, and Age (Gyr) $\sim \mathcal{TN}(6.8,4.0;1,10)$, where, $\mathcal{U}$, ${\rm log\,}\mathcal{U}$, $\mathcal{N}$, and $\mathcal{TN}$ denote uniform, log-uniform, normal, and truncated normal distributions, respectively. Posterior marginals are reported as mean $\pm$ standard deviation, with atmospheric masses expressed in units of planetary mass. Surrogate validation metrics are evaluated on held-out validation points; RMSE is reported in physical units, while $R^2$ measures the fraction of variance explained by the surrogate model.}
\end{table*}

The most striking trend emerging from the interior analysis is a systematic increase in atmospheric mass fraction with orbital distance, with $\log(M_{\rm atm}\,(M_{\rm p}))$ rising from $-1.32$ for TOI-125\,b to $-1.01$ for TOI-125\,e. Notably, the outermost planet TOI-125\,e has both the lowest density in the system and the largest inferred atmospheric mass fraction, as expected if it has retained the most extended volatile envelope. In contrast, TOI-125\,d has the highest bulk density, yet still hosts a significant atmospheric mass fraction; its high density is driven by its large core+mantle mass rather than a depleted envelope, illustrating that bulk density alone is not a reliable proxy for atmospheric mass fraction across planets that span a range of masses. The atmospheric mass fraction trend is also consistent with photo-evaporative mass loss being most efficient for the innermost, most irradiated planets. The broadly super-solar envelope metallicities we infer for all four planets could also be explained by preferential hydrogen loss during the early high X-ray and extreme-ultraviolet phase of the system, which enriches the surviving envelope in heavier species \citep{valatsou_oxygen_2026}. By fixing the rocky interior to an Earth-like composition, our model reduces the degeneracy between core and envelope solutions, allowing the envelope properties to be more robustly constrained; nonetheless, distinguishing between an irradiation-driven and a formation-driven origin for the density contrast will require further observations, such as transmission spectroscopy to directly probe the atmospheric composition.

\section{Conclusions}
\label{sec:conclusions}

We have presented a comprehensive photometric and spectroscopic analysis of the TOI-125 multi-planet system based on new TESS extended-mission data (Sectors~28, 68--69 and 95--96) and archival HARPS RVs. Our main findings are:

\begin{enumerate}
  \item A fourth transiting planet, TOI-125\,e, which is identified with an orbital period $P_\mathrm{e} = 49.0604^{+0.0015}_{-0.0013}$~d and a radius $R_\mathrm{e} = 3.03\pm0.24$~\rearth.
  \item Statistically significant, anti-correlated TTV signals detected in the two inner planets, b and c, with semi-amplitudes $\sim 0.5$ and $\sim 1$~h and a super-period of $P_\mathrm{TTV} \sim 287$~d, consistent with their near-2:1 orbital commensurability.
  \item The simultaneous \trades fit of 53 transit times (planets b and c) and 121 RV measurements yields significantly improved masses for all four planets:
        $M_\mathrm{b} = 8.16_{-0.40}^{+0.89}$~\mearth,
        $M_\mathrm{c} = 7.45_{-0.47}^{+0.77}$~\mearth,
        $M_\mathrm{d} = 12.08_{-1.88}^{+0.31}$~\mearth,
        $M_\mathrm{e} = 5.0_{-1.0}^{+2.0}$~\mearth.
  The joint analysis reduces eccentricity uncertainties by a factor of $\sim3$, with only planet b exhibiting an eccentricity significantly different from zero ($e_b=0.1475^{+0.0073}_{-0.0150}$).

  \item Planets b and c have relatively high bulk densities ($\rho_b = 2.26^{+0.32}_{-0.30}$ g\,cm$^{-3}$ and $\rho_c = 1.96^{+0.30}_{-0.27}$ g\,cm$^{-3}$), which do not support the finding by \citealt{Leleu2024} that (nearly) resonant sub-Neptunes tend to be less dense.

  \item A GLS periodogram peak at $P_f = 105$~d is detected in the RV residuals. We cannot confirm the planetary nature of this residual signal; additional observations are encouraged to assess its origin.
  \item The orbital architecture of the system is very rich. Planets b and c are near, but formally out of, the 2:1 mean motion resonance, with planet b having an eccentricity significantly larger than both the typical capture eccentricity via smooth disc-driven migration and the eccentricity of planet c (despite their similar masses). The c-d-e triplet sits on top of the 3-body resonance with Laplace angle $\lambda_\mathrm{c} - 3\lambda_\mathrm{d} + 2 \lambda_\mathrm{e}$, although libration of this angle is observed in only $<1\%$ of realizations of the system. 
  \item Interior modeling of the four TOI-125 planets reveals a monotonic increase in atmospheric mass fraction with orbital distance (from $\sim$5\% at TOI-125\,b to $\sim$10\% at TOI-125\,e), consistent with photo-evaporative sculpting of the system. We caution that bulk density is not a straightforward tracer of this trend: the low-density planets TOI-125\,c and e are envelope-rich as expected, but the dense TOI-125\,d also retains a substantial envelope, its high density instead reflecting its large rocky mass. We cannot uniquely attribute the trend to atmospheric escape rather than formation with the current data.
\end{enumerate}

TOI-125 is among a growing sample of compact multi-planet systems for which the joint TTV+RV approach provides the most stringent constraints on planetary masses and eccentricities, including: K2-19 \citep{Nespral_2017}, K2-138 \citep{christiansen_2018}, TOI-2525 \citep{Trifonov_2023}, and TOI-1130 \citep{Borsato_2024}. This highlights the significant improvement in the characterization of such systems that can be achieved by incorporating TTVs, when available. It also underscores the importance of continued monitoring of known planetary systems to uncover additional companions and further refine the planetary parameters. TOI-125 provides a valuable opportunity to compare the atmospheres of planets that formed in the same disk but experienced different levels of stellar irradiation. Indeed, the system was selected for the James Webb Space Telescope NIRSpec GO-4126 program to characterize the atmospheres of planets b and c through transmission spectroscopy. Our updated planetary masses and densities provide improved constraints on their bulk properties, supporting the interpretation of the JWST observations. The refined ephemerides will also facilitate the scheduling of future transit observations.

\begin{acknowledgements}
We are grateful to the anonymous referee for their insightful comments, which have helped improve the clarity of the manuscript. 
L.N. acknowledges financial contribution from the INAF Large Grant 2023 ``EXODEMO''. 
P.Le. acknowledges support from CHEOPS ASI-INAF agreement n. 2019-29-HH.0. 
G.P.\ acknowledges support from the European Union (ERC Starting Grant DiscEvol, project number 101039651) and from Fondazione Cariplo, grant No. 2022-1217. Views and opinions expressed are, however, those of the author(s) only and do not necessarily reflect those of the European Union or the European Research Council. Neither the European Union nor the granting authority can be held responsible for them.
C.D. acknowledges support from the Swiss National Science Foundation under grant TMSGI2\_211313 and the COPL project funding for Evolution and Diversity of Super-Earth Atmospheres.
This publication makes use of The Data \& Analysis Center for Exoplanets (DACE), which is a facility based at the University of Geneva (CH) dedicated to extrasolar planets data visualization, exchange and analysis. DACE is a platform of the Swiss National Centre of Competence in Research (NCCR) PlanetS, federating the Swiss expertise in Exoplanet research. The DACE platform is available at \url{https://dace.unige.ch}. 
This paper includes data collected by the TESS mission. Funding for the TESS mission is provided by the NASA's Science Mission Directorate. 
This work has made use of data from the European Space Agency (ESA) mission \textit{Gaia} (\url{https://www.cosmos.esa.int/gaia}), processed by the \textit{Gaia} Data Processing and Analysis Consortium (DPAC). 
This work is also based on observations collected at the European Southern Observatory under ESO programmes: 1102.C-0249(A), 1102.C-0923(A). 
We acknowledge the use of the following software packages:
\texttt{astropy} \citep{Astropy2018},
\texttt{juliet} \citep{Espinoza2019}.
The simulations in this paper made use of the REBOUND N-body code \citep{rein_liu_2012}.
\end{acknowledgements}

%%==========================================================================
\bibliographystyle{aa}
\bibliography{aa} 

%%==========================================================================
%% Appendix: Complete T0 table (excerpt)
\appendix
\section{Extra tables and figures}
%\label{app:t0}

\begin{table}[ht]
\centering
\caption{Individual transit times for TOI-125\,b, TOI-125\,c, TOI-125\,d, and TOI-125\,e.% The complete machine-readable table is available at the CDS.
}
\label{tab:t0s}
\small
\begin{tabular}{lccc}
\toprule\toprule
Planet & $T_0$ (\bjdtdb $- 2\,457\,000$) & $+\sigma_{T_0}$ (min) & $-\sigma_{T_0}$ (min) \\
\midrule
b & 1327.4330 & 5.0 & 3.9 \\
b & 1332.0792 & 8.3 & 6.2 \\
b & 1336.7339 & 5.9 & 5.2 \\
b & 1341.3938 & 3.9 & 4.7 \\
b & 1346.0469 & 3.4 & 3.1 \\
b & 1350.6986 & 6.5 & 4.8 \\
b & 1355.3615 & 6.1 & 4.6 \\
b & 1359.9955 & 4.0 & 5.9 \\
b & 1364.6689 & 6.2 & 5.4 \\
b & 1369.3194 & 4.1 & 3.5 \\
b & 1373.9709 & 9.9 & 8.1 \\
b & 1378.6242 & 4.9 & 5.3 \\
b & 2062.4248 & 11.9 & 8.9 \\
b & 2067.0848 & 3.6 & 3.6 \\
b & 2071.7344 & 5.1 & 4.2 \\
b & 2076.3824 & 4.9 & 4.4 \\
b & 2081.0462 & 3.9 & 5.5 \\
b & 3155.5704 & 6.2 & 4.2 \\
b & 3160.2291 & 10.8 & 11.2 \\
b & 3164.8817 & 6.4 & 5.1 \\
b & 3169.5299 & 5.9 & 6.0 \\
b & 3174.1811 & 6.2 & 10.9 \\
b & 3178.8434 & 11.1 & 9.3 \\
b & 3183.4861 & 5.6 & 11.5 \\
b & 3188.1515 & 10.5 & 11.6 \\
b & 3197.4346 & 5.7 & 7.4 \\
b & 3202.0675 & 5.3 & 6.3 \\
b & 3885.8401 & 14.8 & 6.7 \\
b & 3890.4890 & 8.1 & 6.0 \\
b & 3899.7866 & 4.1 & 4.9 \\
b & 3904.4493 & 5.9 & 5.1 \\
b & 3913.7619 & 8.8 & 8.9 \\
b & 3918.4066 & 5.5 & 4.8 \\
b & 3923.0605 & 12.1 & 8.1 \\
b & 3927.7157 & 16.1 & 4.7 \\
b & 3932.3685 & 6.2 & 13.6 \\
c & 1334.4637 & 7.0 & 7.5 \\
c & 1343.6093 & 7.3 & 8.5 \\
c & 1352.7546 & 6.7 & 7.3 \\
c & 1361.9101 & 4.3 & 4.6 \\
c & 1371.0572 & 5.2 & 4.9 \\
c & 1380.2093 & 9.1 & 8.1 \\
c & 2066.8096 & 4.8 & 4.0 \\
c & 2075.9706 & 7.6 & 7.8 \\
c & 2085.1389 & 13.7 & 9.3 \\
c & 3156.2955 & 18.9 & 10.1 \\
c & 3165.4339 & 18.7 & 8.7 \\
c & 3174.5824 & 16.6 & 11.5 \\
c & 3202.0669 & 6.3 & 8.7 \\
c & 3888.7799 & 7.8 & 6.7 \\
c & 3897.9406 & 8.5 & 8.8 \\
c & 3916.2374 & 7.0 & 7.1 \\
c & 3925.4004 & 6.5 & 7.2 \\
d & 1342.8510 & 4.7 & 4.5 \\
d & 1362.8304 & 4.2 & 4.2 \\
d & 2062.1754 & 4.6 & 5.3 \\
d & 2082.1575 & 4.2 & 5.2 \\
d & 3161.1518 & 6.2 & 6.2 \\
d & 3201.1355 & 3.9 & 4.7 \\
d & 3900.4592 & 4.6 & 4.1 \\
e & 1373.4950 & 6.5 & 5.1 \\
e & 3188.7269 & 17.7 & 22.4 \\
e & 3924.6307 & 15.9 & 12.6 \\
\bottomrule
\end{tabular}
\end{table}

\begin{figure*}[htbp]
    \centering
    \includegraphics[width=0.48\linewidth]{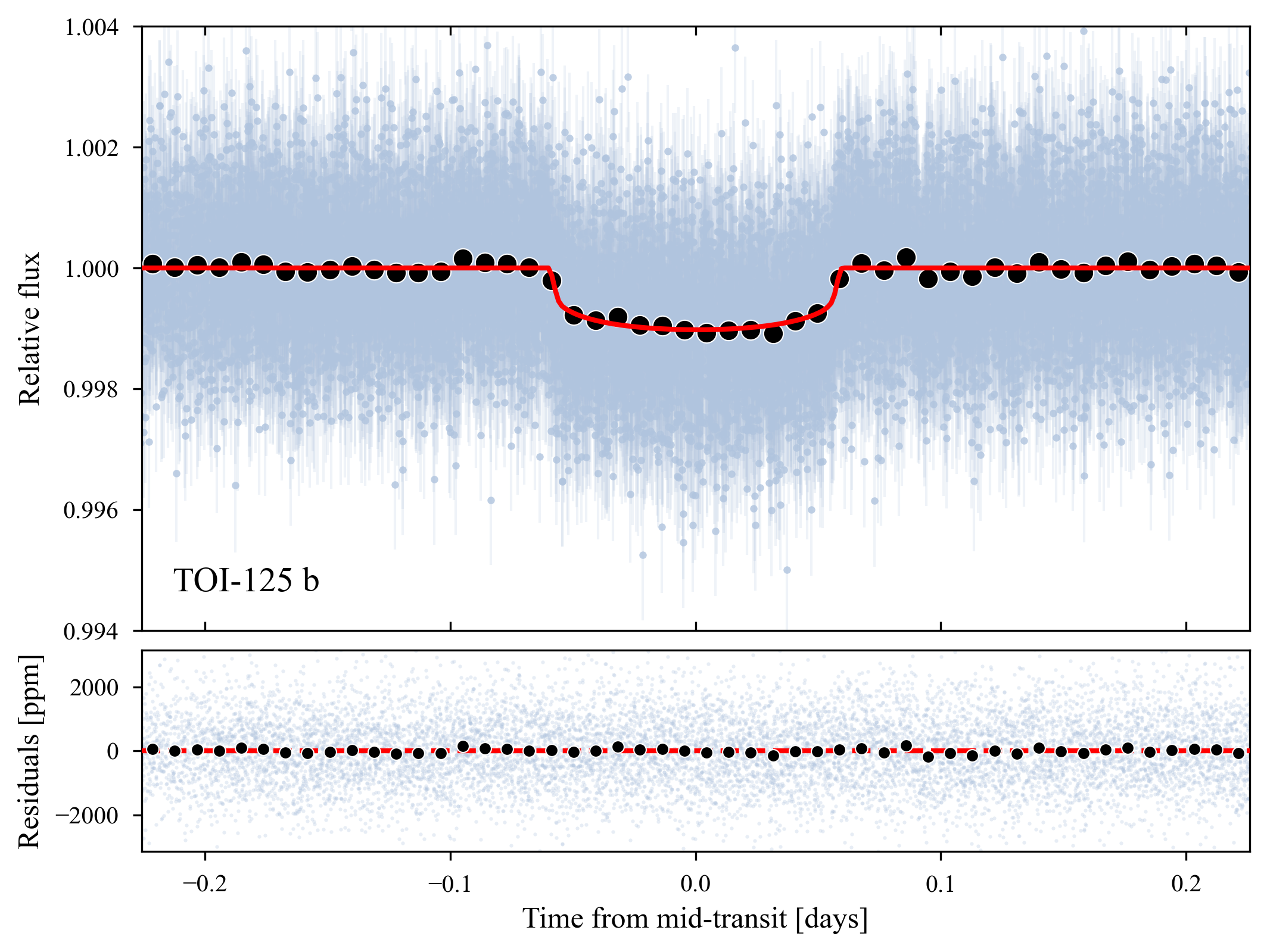}
    \hfill
    \includegraphics[width=0.48\linewidth]{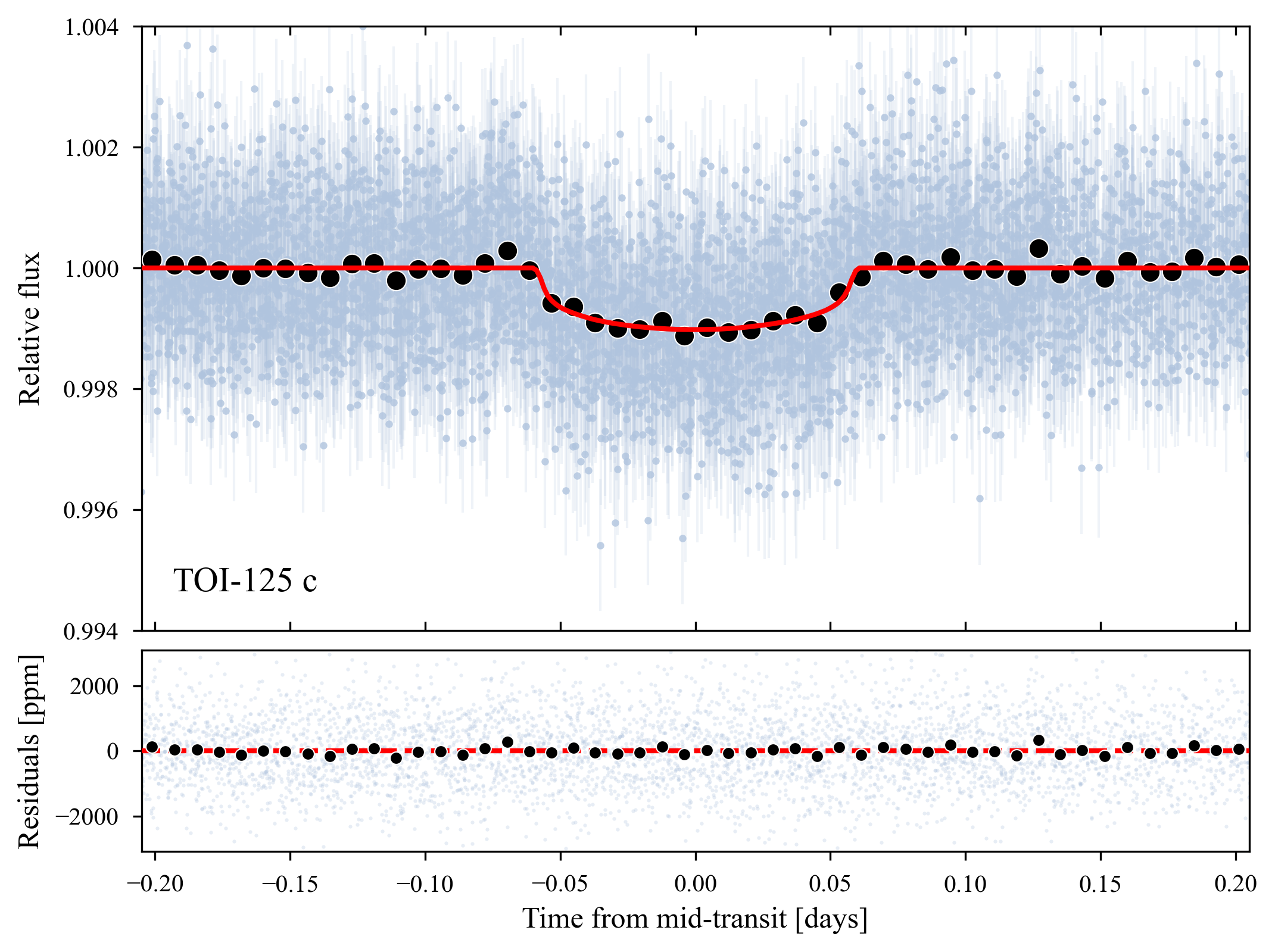}
    \vspace{0.5cm}
    \includegraphics[width=0.48\linewidth]{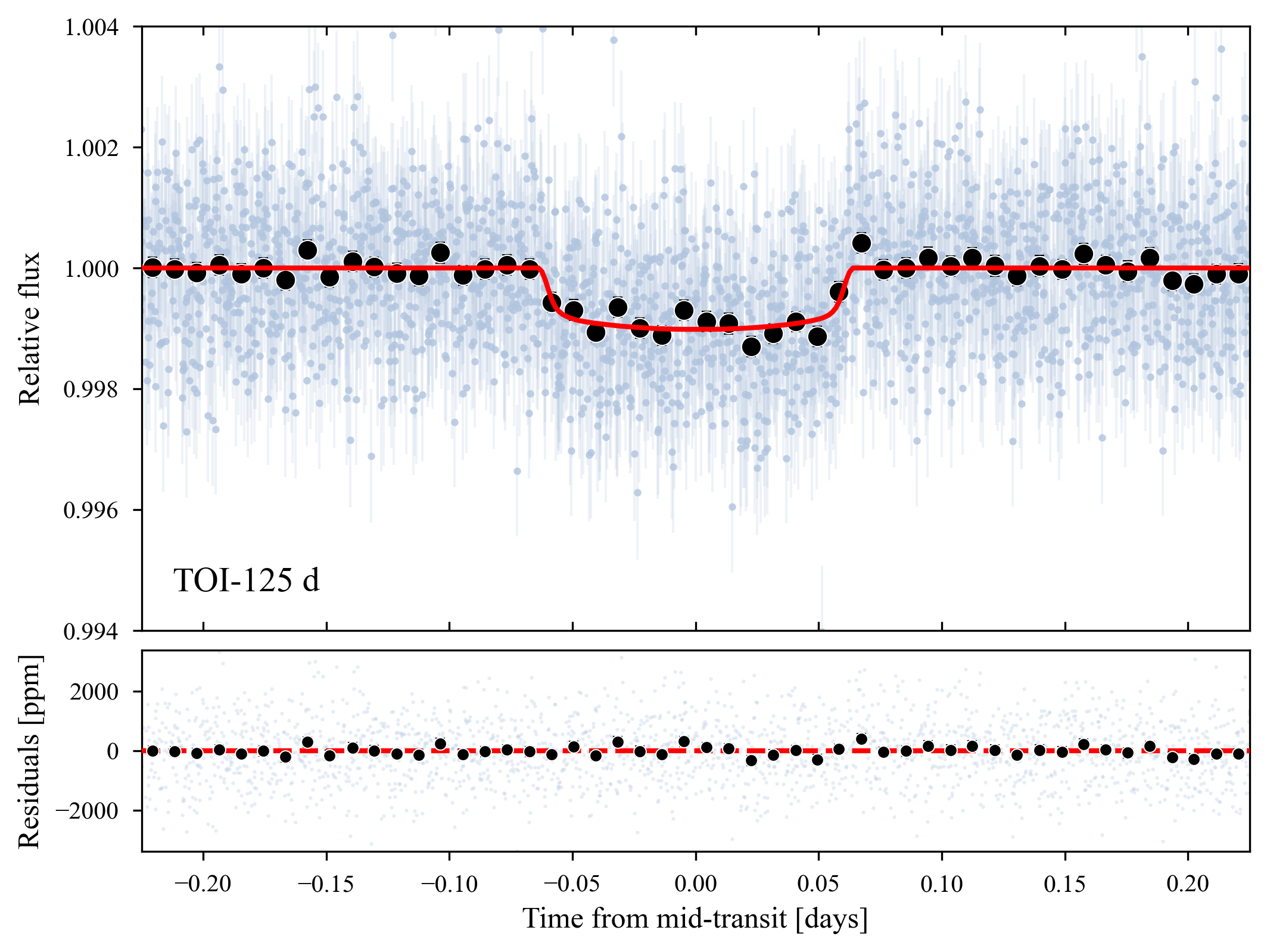}
    \hfill
    \includegraphics[width=0.48\linewidth]{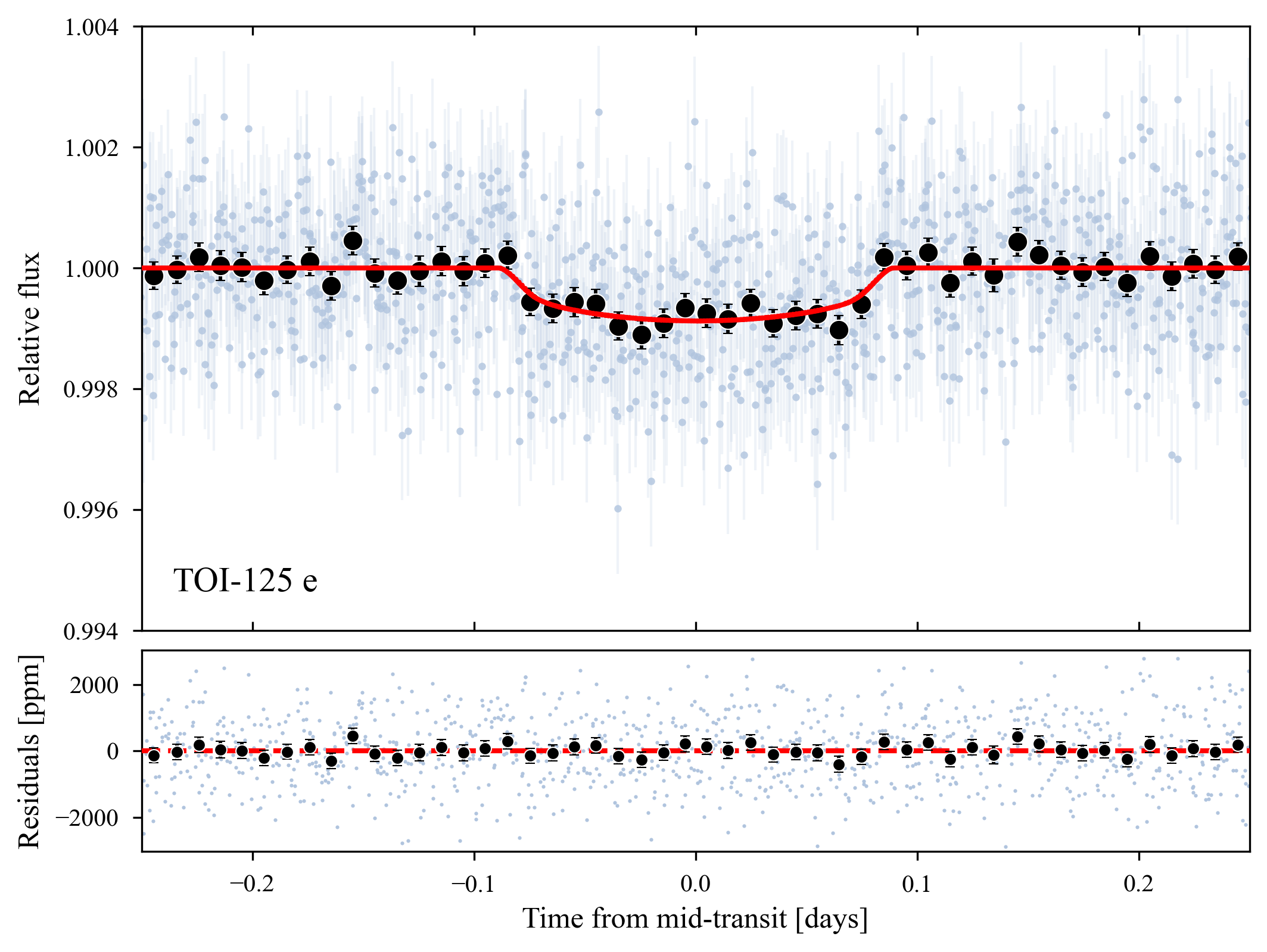}
    \caption{Phase-folded transit light curves for all TOI-125 planets. The upper panel displays the TESS relative flux (light blue points) along with the binned data (black circles) and the best-fit transit model (red line). The lower panel shows the corresponding residuals in ppm.}
    \label{fig:phased_transits}
\end{figure*}

\begin{figure*}
    \centering
    \includegraphics[width=\textwidth]{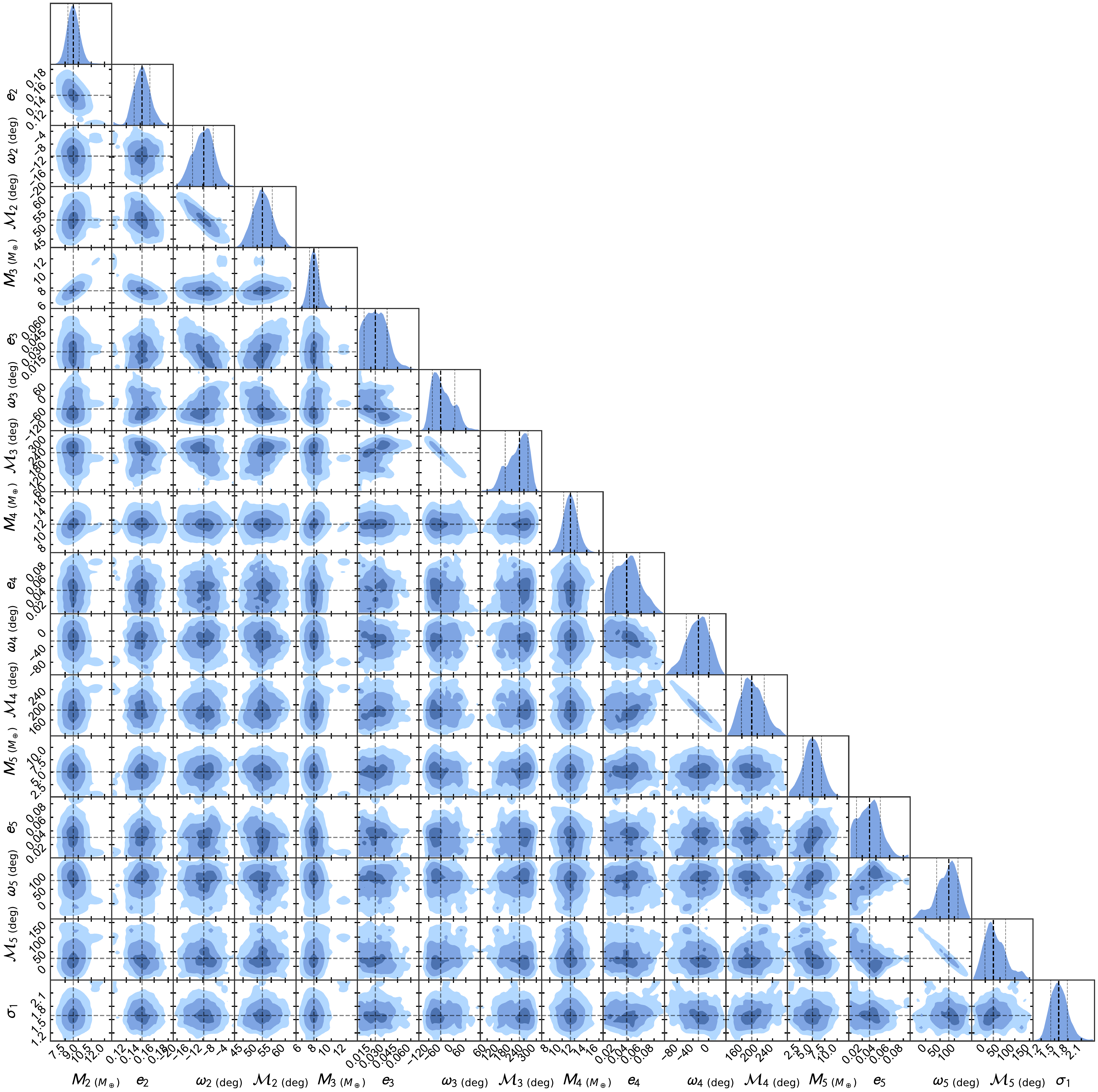}
    \caption{Corner plot displaying the posterior probability distributions for the 5-body joint TTVs and RVs fit. The diagonal panels show the 1D marginalized posteriors for the planetary masses ($M$), eccentricities ($e$), arguments of periastron ($\omega$), and mean anomalies ($\mathcal{M}$), alongside the RV jitter ($\sigma_\mathrm{1}$). The off-diagonal panels show the 2D covariances between parameters. The figure was produced with \texttt{pygtc} \citep{Bocquet_2016}; the histograms were smoothed with a Gaussian kernel of one bin width.}
    \label{fig:corner_plot}
\end{figure*}

%\section{Interior structure}
%\label{app:structure}

\begin{figure*}[t]
    \centering
    \begin{subfigure}[t]{0.49\textwidth}
        \centering
        \includegraphics[width=\linewidth]{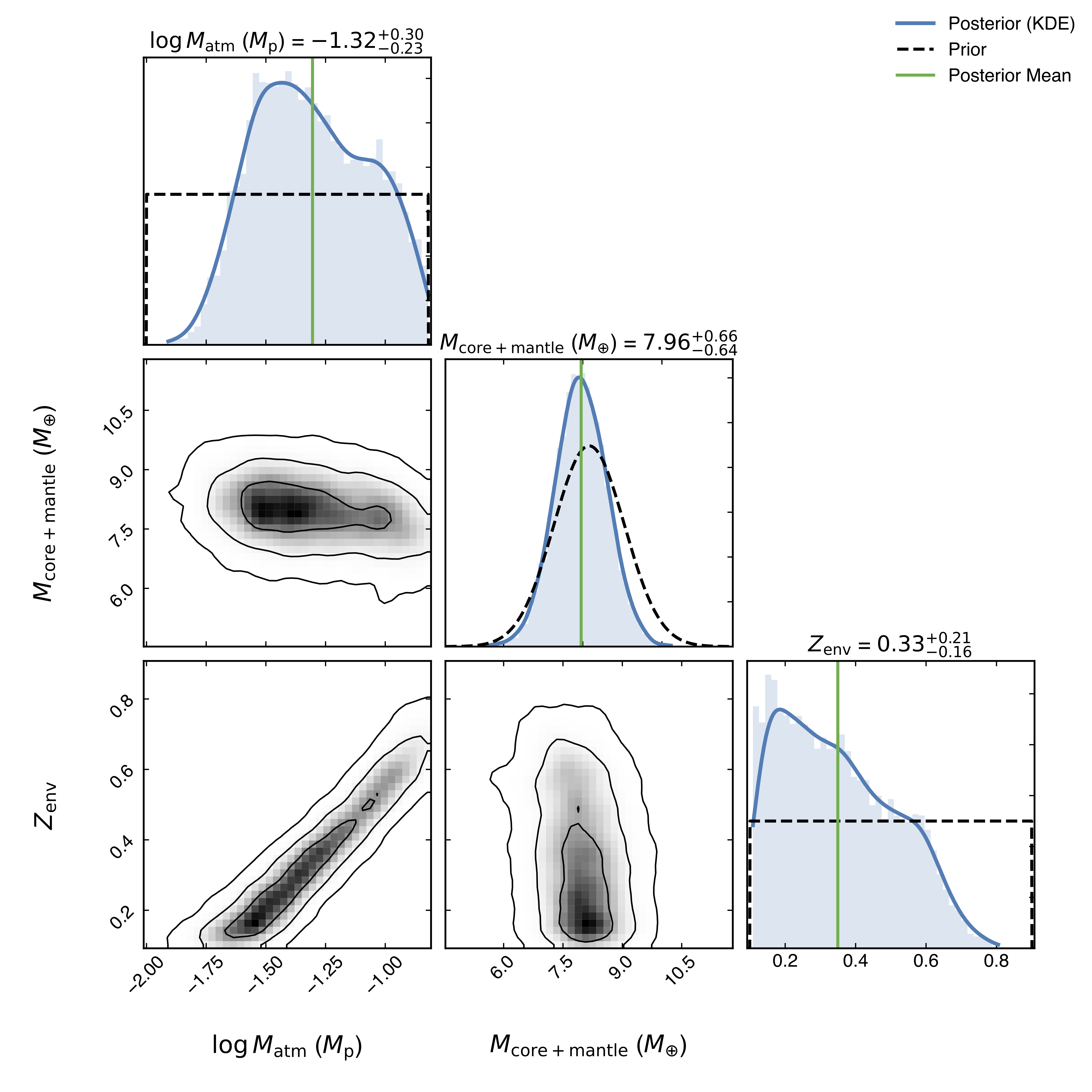}
        \caption{TOI-125\,b}
        \label{fig:surrogate_posteriors_b}
    \end{subfigure}\hfill
    \begin{subfigure}[t]{0.49\textwidth}
        \centering
        \includegraphics[width=\linewidth]{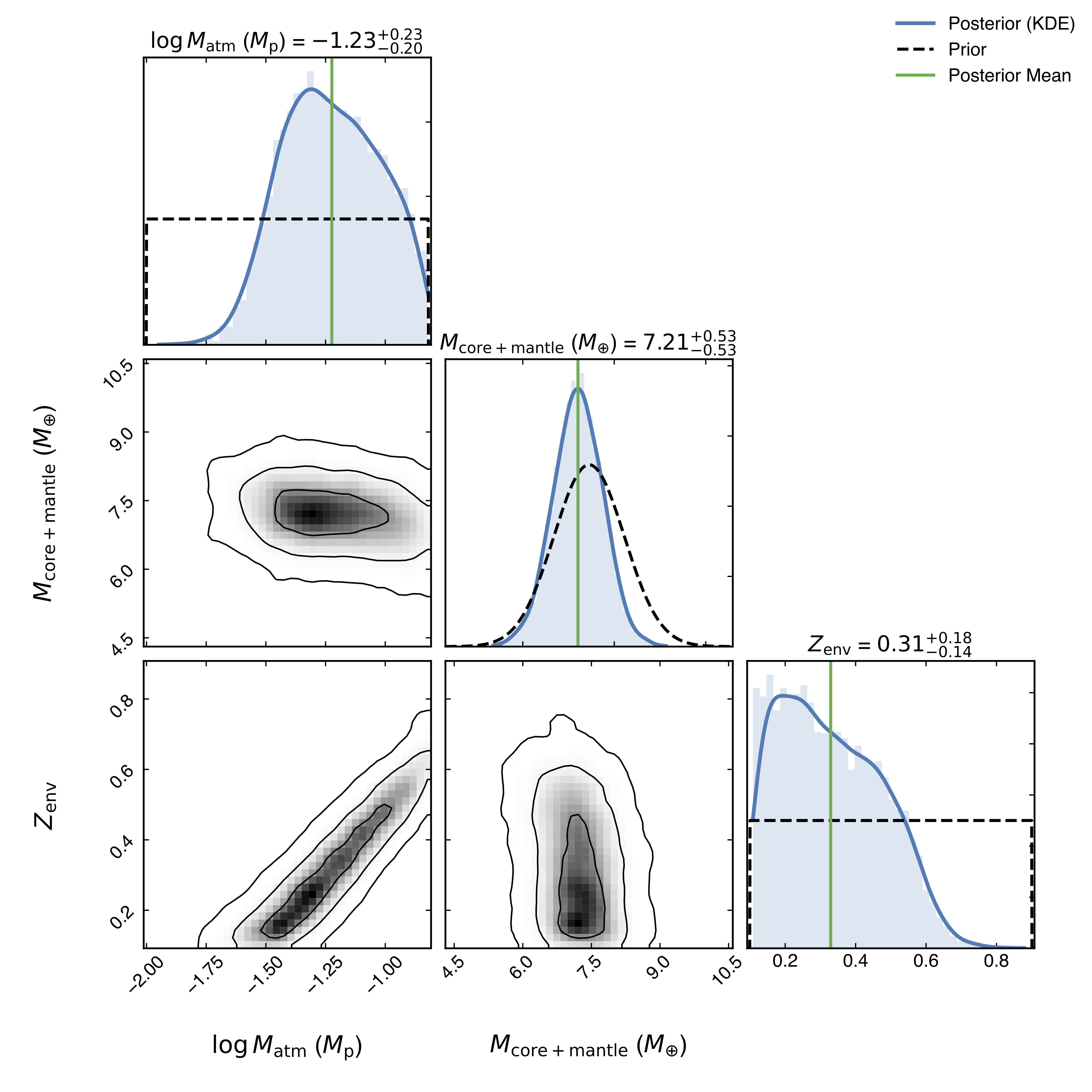}
        \caption{TOI-125\,c}
        \label{fig:surrogate_posteriors_c}
    \end{subfigure}
    \vspace{0.5em}
    \begin{subfigure}[t]{0.49\textwidth}
        \centering
        \includegraphics[width=\linewidth]{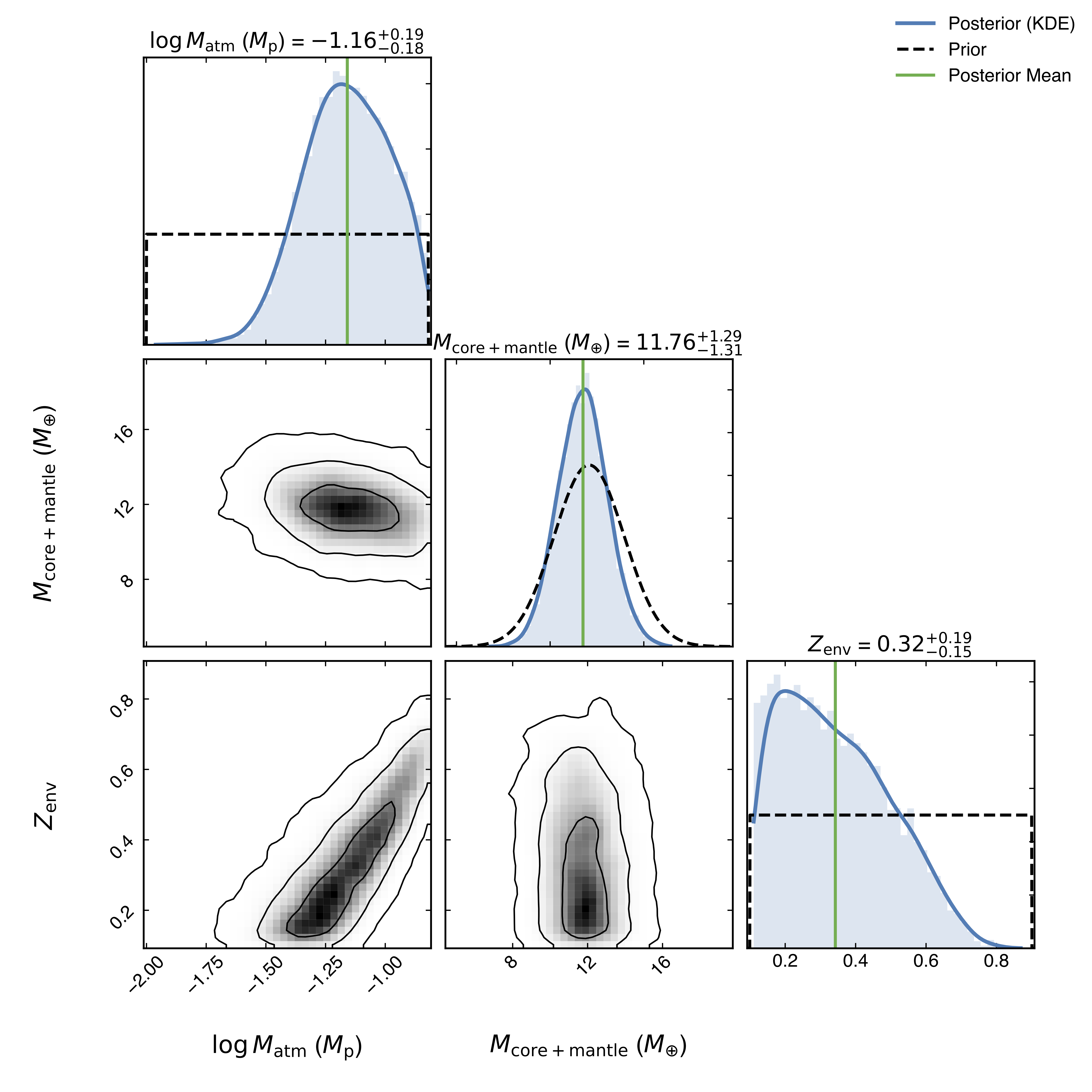}
        \caption{TOI-125\,d}
        \label{fig:surrogate_posteriors_d}
    \end{subfigure}\hfill
    \begin{subfigure}[t]{0.49\textwidth}
        \centering
        \includegraphics[width=\linewidth]{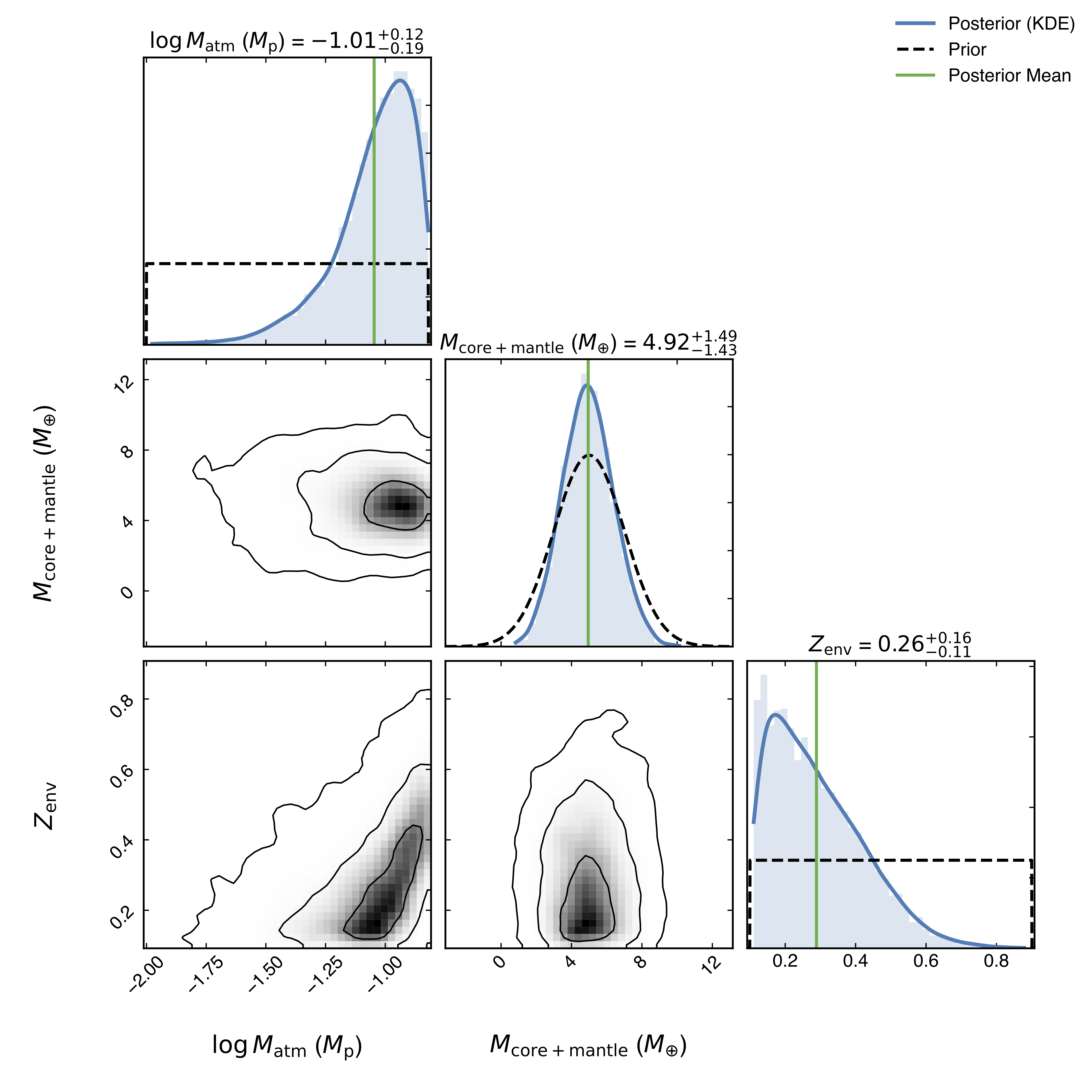}
        \caption{TOI-125\,e}
        \label{fig:surrogate_posteriors_e}
    \end{subfigure}

    \caption{Posterior distributions and parameter correlations from the inference model based on \cite{Dorn2015, Dorn2017} and \citet{luo_majority_2024} for the planets of the TOI-125 system: (a) TOI-125\,b, (b) TOI-125\,c, (c) TOI-125\,d, and (d) TOI-125\,e. Diagonal panels show one-dimensional marginal posterior distributions for the logarithm of the atmospheric mass ($M_{\mathrm{atm}}\,(M_{\rm p})$), core+mantle mass ($M_{\mathrm{core+mantle}}$), and envelope metallicity ($Z_{\mathrm{env}}$). Solid blue curves represent kernel density estimates of the posterior, while dashed black lines indicate the corresponding prior distributions. Vertical green lines mark posterior mean values, with annotated uncertainties indicating the central credible intervals. Off-diagonal panels display two-dimensional posterior density contours, illustrating correlations between inferred parameters.}

    \label{fig:surrogate_posteriors}
\end{figure*}

\end{document}